\documentclass[a4paper, onecolumn, 11pt]{quantumarticle}
\pdfoutput=1
\usepackage[utf8]{inputenc}
\usepackage[english]{babel}
\usepackage[T1]{fontenc}
\usepackage{amsmath}
\usepackage{hyperref}
\usepackage{amsfonts}
\usepackage{amssymb}
\usepackage{tikz}
\usepackage{lipsum}
\usepackage{bm}
\usepackage{enumitem}

\usepackage{mathrsfs}
\usepackage[numbers,sort&compress]{natbib}

\begin{document}
\title{Symmetric Barankin bounds in Gaussian quantum metrology}

\author{Chiranjib Mukhopadhyay}
\email{chiranjib.mukhopadhyay@uestc.edu.cn}
\affiliation{Institute of Fundamental and Frontier Sciences, University of Electronic Science and Technology of China, Chengdu 611731, China}
\affiliation{Key Laboratory of Quantum Physics and Photonic Quantum Information, Ministry of Education, University of Electronic Science
and Technology of China, Chengdu 611731, China}

\date{}
%
%%%%%%%%%%%%%%%%%%%%%%%%%%%%%%%%%%%%%%%%%%%%%%%%%%%%%%%%%%
\begin{abstract}
While the single-parameter locally unbiased quantum estimation problem admits an asymptotically tight precision limit in the form of quantum Cramer-Rao bound, imposing additional constraints via demanding the estimator to be unbiased at several other test-points leads us to the Barankin formulation. The symmetric formulation of Barankin bound is tight in principle, but obtaining a tractable expression in the Gaussian setting has remained a challenge. We provide a general analytical expression for the Quantum Barankin bound in the multi-mode Gaussian setting. In the single-and two-mode settings, we fully work out illustrative examples for Gaussian thermometry and phase estimation using this analytical approach.  In addition to yielding exact results for symmetric Barankin bounds, our approach also flags fundamental restrictions on the choice of test-point locations. 

\end{abstract}
\maketitle

\tableofcontents
%%%%%%%%%%%%%%%%%%%%%%%%%%%%%%%%%%%%%%%%%%%%%%%%%%%%%%%%%%
\section{Introduction} 

Enhanced sensing capability of quantum probes is now widely regarded as a pivotal technology for healthcare, defence, mineral exploration \cite{degen2017quantum} as well as search for fundamental physics \cite{2011}. In keeping with diverse operational requirements, many platforms for building quantum sensor probes have been proposed and analyzed in detail including interferometric photonic probes \cite{giovannetti2004quantum,giovannetti2006quantum,giovannetti2011advances}, probes exploiting many-body quantum interactions \cite{Montenegro_2025, venuti2007quantum, zanardi2008quantum,ilias2022criticality, rams2018limits, puig2025from}, electronic structure of matter \cite{zhang2024rydberg, mihailescu2025uncertain}, mechanical motion of massive resonators \cite{liu2026cavity,RevModPhys.86.1391} as well as several hybrid platforms combining aspects of each. However, the theoretical basis for claiming quantum enhancement in sensing precision invariably relies on the canonical approach of maximum-likelihood estimation theory, i.e., quantum Cramer-Rao bounds \cite{paris2009quantum}. The appeal of this approach is mainly threefold -- (i) for single-parameters the Cramer-Rao bound is asymptotically tight, (ii) a single number called the quantum Fisher information serves to completely characterize the attainable precision, thereby providing an established quantitative pathway towards quantum enhancement claims, (iii) in the asymptotic limit the bound agrees exactly with Bayesian estimation protocols usually employed in real-life, thereby providing a useful benchmark. However, despite its successes, the Cramer-Rao approach is fundamentally one of local estimation, i.e., the estimator is only required to be unbiased at exactly one parameter value. Thus, in order to build a quantum sensor over a wide operating range, one has to be extremely careful about extrapolating the domain of relevance of the Cramer-Rao approach. Global quantum metrology, i.e., study of quantum sensors with a finite operating range, therefore turns out to be an approach of real practical value. Several approaches to global quantum metrology have been proposed recently, roughly divided in two camps - frequentist~\cite{Hayashi_2022,zhou2024strict,mukhopadhyay2024modular,mukhopadhyay2025saturable} and Bayesian~\cite{Tsang_2012, Lu_2016, Boeyens_2025, Rubio_2022, PhysRevLett.127.190402, zeng2026globalprecisionlimitscritical}, see Ref.~ \cite{Mukhopadhyay_2025} for a review. The Barankin approach \cite{barankin1949locally} relevant to this paper is a frequentist approach which was pioneered in the quantum setting by Gessner and Smerzi \cite{Gessner_2023}. This approach generalizes the construction of early thermometers, whereby the thermometer would be calibrated precisely at several distinct points (usually phase-transition points of well-known materials of the day). Likewise, the Barankin estimator is constrained to be unbiased at several test points in addition to maintaining local unbiasedness at the true parameter value. These extra constraints naturally serve to generally lift the variance of the Barankin estimators above the corresponding Cramer-Rao estimators furnishing a more useful bound for real-life sensing over an extended range of parameters. However, the trade-off is of computational simplicity. For the usual symmetric formulation of quantum Barankin bounds which is most akin to the standard Cramer-Rao approach, this difficulty has been recognized in recent literature and an attempt of bypassing it via the right-division framework even at the cost of a looser bound have been made by Reichert et al \cite{reichert2026quantumbarankinboundslocal}.  \\

In this paper, we formulate a general approach to compute \emph{symmetric} Barankin bounds for any number and location of test-points with multi-mode Gaussian quantum probes. Roughly speaking, the approach uses the Bargmann kernel representation of Gaussian quantum states to solve the finite-difference Lyapunov equation for the Barankin formalism and yields all Barankin matrix elements in terms of Hermite polynomial sums. This expression can be further processed to yield fast-converging exact integral forms for all Barankin matrix elements. We also fully work out two representative examples for single-mode Gaussian metrology - viz., thermometry and phase estimation using this formalism. For both, a common feature emerges. While the single test-point Barankin bound (the so-called Hammersley-Chapman-Robbins bound) is always finite ; for multiple test-points at arbitrary locations allowed within the scope of the theory, the maximum Barankin variance diverges. However, for specific choices of test-points outside pathologically located ones, the corresponding Barankin bound is generally finite and can be efficiently worked out by our formulae.

\section{Frequentist approaches to global quantum metrology}  

Let us first briefly review the general ideas behind global metrology focusing on the frequentist picture. Suppose a quantum state (probe) $\rho_{\theta}$ encodes an unknown parameter $\theta$. Our task is - (i) measure this quantum state $\rho_\theta$ with a POVM $\Pi (\textbf{x})$ of our choosing and extract the outcome statistics $\textbf{x}$, (ii) construct an estimator $\hat{\theta}(\textbf{x})$. (iii) find an estimate of the parameter value from this estimator. Our aim is to find the best possible estimator, i.e., to make its variance $\textrm{Var}[\hat{\theta}(\textbf{x})]$ as small as possible subject to some constraints. Imposing additional constraints are vital, since otherwise one can simply devise a constant estimator $\hat{\theta}(\textbf{x})=42$ independent of parameter value that will trivially have zero variance but will not convey any information about $\theta$. The nature of these additional constraints determine the nature of the estimator and ultimately the achievable precision. If we only assume the constraint of \textit{local} unbiasedness, i.e., $E[\hat{\theta}(\textbf{x})]{=} \theta_0$ at the true parameter value $\theta_0$ as well as $\partial_\theta E[\hat{\theta}(\textbf{x})]_{\theta=\theta_0}{=}1$, then the best possible estimator is the so called maximal-likelihood estimator and its variance is lower-bounded by the Cramer-Rao bound. 

\begin{equation}
    \textrm{Var}[\hat{\theta}(\textbf{x})] \geq \frac{1}{\mathcal{MF}(\theta,\Pi)}
\end{equation}

\noindent where $\mathcal{M}$ is the number of shots and $\mathcal{F}$ is called the Fisher information of the statistical model and for our choice of $\Pi (\textbf{x})$, given by 

\begin{equation}
    \mathcal{F}(\theta,\Pi) = \sum_{i}\dfrac{(\partial_\theta p^{(i)} (\textbf{x}))^2}{p^{(i)}(\textbf{x})} ; \textrm{where for $i$-th outcome}~ p^{(i)}(\textbf{x}) \propto \textrm{Tr}[\Pi^{(i)}(\textbf{x}) \rho_\theta]
\end{equation}

\noindent Notice the choice of POVM $\Pi$ directly enters into the bound. Optimizing over all such POVMs to yield the narrowest possible estimator results in the \emph{quantum} Cramer-Rao bound 

\begin{equation}
    \textrm{Var}[\hat{\theta}(\textbf{x})] \geq \frac{1}{M\mathcal{F}_Q(\theta)} \textrm{where}~ \mathcal{F}_{Q}(\theta) = \max_{\Pi} \mathcal{F}(\theta,\Pi)
\end{equation}

\noindent $\mathcal{F}_{Q}(\theta)$ is called the \emph{quantum} Fisher information. This maximization can be done via solving the so-called Lyapunov equation for operator $L$ called the symmetric logarithmic derivative such that 
\begin{equation}
    \rho_\theta L + L\rho_\theta = \partial_\theta \rho_\theta ~\textrm{whereupon}~ \mathcal{F}_Q(\theta) {=} \textrm{Tr}[\rho_\theta L^2]
\end{equation}

\noindent Please note that the derivative term ultimately comes from the local unbiasedness constraint $\partial_\theta E[\hat{\theta}(\textbf{x})]_{\theta=\theta_0}{=}1$ above. This will be useful in the subsequent description. \\

\noindent What if we want to go beyond the local estimation paradigm and want to incorporate the full information of the parameter landscape? We can think of two complementary approaches. In the first approach, we know that if the parameter landscape is analytic, then knowing all the derivatives at a single point of the landscape amounts to knowing the entire landscape. Thus, one can impose more and more higher order individually \emph{local} constraints on the estimator of the form $\partial^k_\theta E[\hat{\theta}(\textbf{x})]_{\theta=\theta_0}{=}f_k(\theta_0)$. This is the core idea behind the Bhattacharyya bound \cite{bhattacharyya1946some}. The appeal of this approach is obvious: one can simply perturbatively expand and ``globalize" the Cramer-Rao bound order-by-order. The pitfall of this approach is equally obvious, if the  landscape is not analytic, the approach does not survive the first such problematic point. The second approach is to incorporate information from various points chosen from the parameter landscape directly. 
This is the Barankin approach \cite{barankin1949locally}, which is the main focus of this work. \\

\noindent Within the same statistical model discussed until now, let us now pick test points $\lbrace\theta_k=\theta+\Delta_k \rbrace$ for $k\in [1,M]$. The symmetric quantum Barankin bound can be formulated in terms of a collection of Hermitian operators $X_k$, defined through the Lyapunov equations

\begin{equation}
    \rho X_k+X_k\rho=2\rho_k,
\end{equation}
% \rho X_k+X_k\rho=2\rho_k,
% }
% \tag{1}
% ]

\noindent where $\rho=\rho_\theta$ and $\rho_k=\rho_{\theta_{k}}$. These operators can be seen as essentially finite-difference analogues to the symmetric logarithmic derivatives appearing in the usual Cramer-Rao formalism. Indeed, when a test point approaches the true parameter value, they reduce to the SLD Lyapunov equation and this provides a useful consistency check in all subsequent calculations. The raw overlap matrix, which we hence call the Barankin matrix, is defined by $[\bm{Q}]_{kl}=\textrm{Tr}[\rho_k X_l]$. Since the test states are normalized, we may also define the central Barankin matrix as $\bm{G}_{kl}=\bm{Q}_{kl}-1 =\frac{1}{2}\textrm{Tr} \left[\rho{ \lbrace X_k-\mathbb I, X_l-\mathbb I\rbrace}\right]$. Finally, putting terms together, the symmetric quantum Barankin bound for the specified collection of test points is then given by 

\begin{equation}
\textrm{Var}(\hat{\theta})_{\textrm{Barankin}} \geq \bm{\Delta}^{T} \textbf{G}^{-1} \bm{\Delta},
\end{equation}
% [
% \boxed{
% 
% }
% \tag{4}
% ]

\noindent  where $\boldsymbol{\Delta}=[\Delta_1,\ldots,\Delta_M]^T$. If $M=1$, the resulting bound is also known in literature as the Hammersley–Chapman–Robbins bound \cite{hammersley1950estimating,chapman1951minimum}. When we refer to the \emph{optimal} Barankin bound, in a fully general sense we mean 
\begin{equation}
    (\textrm{Var}[\theta])_{\textrm{Barankin}} = \sup_{\bm{\Delta}, M} \bm{\Delta}^{T} \textbf{G}^{-1} \bm{\Delta}
\end{equation}
However, in specific examples we study, depending on context, we will use $(\textrm{Var}[\theta])_{\textrm{Barankin}}$ as a convenient shorthand of the optimal Barankin variance reached in the protocol in question.

\section{General expression of Gaussian symmetric Barankin bound}
We begin by noting that a general $N$-mode full-rank mixed Gaussian state $\rho$ with covariance matrix $V$ can be transformed into a thermal state by a Gaussian Unitary $U$ (symplectic transformation $S$) acting on it via the Williamson decomposition, that is, 

\begin{equation}
    V {=} S\left(\bigoplus_{j=1}^{N} \nu_j \mathbb{I}_2\right)S^T
\end{equation}
with the thermal parameters $q_j{=}(\nu_j{-}1)/(\nu_{j}+1)$, and $\nu_j = \coth(1/2T_j)$ in terms of the temperature $T_j$ of the $j$-th mode. The rotated thermal state \[\tau=U^\dagger\rho U{=}\bigotimes_{j=1}^{N} (1-q_j)q_j^{a_j^{\dagger}a_j}\] is diagonal in the Fock basis $|\textbf{n}\rangle{=}|n_1,\cdots,n_N\rangle$ with corresponding eigenvalues \[\lambda_{\textbf{n}}{=}\prod_{j=1}^N (1-q_j)q_j^{n_j}\] Rotating $k$-th test state $\rho_k$ by the same Gaussian unitary $U$ yields  $\sigma_k{=}U^{\dagger}\rho_k U$. Now, from the Lyapunov equation  $\tau\tilde{X}_k{+}\tilde{X}_k\tau{=}2\sigma_k$ in this transformed basis, writing in terms of Fock-basis matrix elements we end up with
\begin{align}
(\lambda_{\textbf{m}}+ \lambda_{\textbf{n}})[\tilde{X}_k]_{\textbf{mn}}{=} 2[\sigma_k]_{\textbf{mn}} {\implies} [\tilde{X}_k]_{\textbf{mn}}{=} \frac{2[\sigma_k]_{\textbf{mn}}}{(\lambda_{\textbf{m}}+ \lambda_{\textbf{n}})} {\implies} [\bm{Q}]_{kl} {=} 2\sum_{\textbf{m},\textbf{n}} \frac{(\sigma_k)_{\textbf{mn}} (\sigma_l)_{\textbf{nm}}}{\lambda_{\textbf{m}}+\lambda_{\textbf{n}}}
\end{align}
Now, we still have to find the elements $(\sigma_{k})_{\textbf{m}\textbf{n}}$. To do so, we expand $\sigma_k$ in the multimode coherent state basis $|\bm{\alpha}\rangle=e^{\bm{\alpha}^T \textbf{a}^\dagger}|\textbf{0}\rangle $ with coefficients in the form 

\begin{equation}
\langle\textbf{0}|e^{\textbf{z}^T\textbf{a}}\sigma_ke^{\textbf{w}^T\textbf{a}^\dagger}|\textbf{0}\rangle =   \displaystyle{\sum_{\textbf{m}, \textbf{n}\geq 0} \frac{(\sigma_k)_{\textbf{mn}}}{\sqrt{\textbf{m}! \textbf{n}!}} \textbf{z}^{\textbf{m}}\textbf{w}^{\textbf{n}} }
\label{eq:fockall}
\end{equation}

\noindent Notice the Fock-state expansion coefficients $(\sigma_k)_{\textbf{mn}}$ turned up because we expanded the matrix elements in the Fock-basis. However, this multimode coherent-state basis expansion is simply the Bargmann kernel $\mathcal{K}$  of the test state $\sigma_k$ \cite{bargmann1961hilbert,bargmann1967hilbert}. Since the test state is a Gaussian operator, the most general form of $\mathcal{K}$ reads 
\begin{equation}
    \mathcal{K}_{k}(\textbf{z}, \textbf{w}) =    C_k~\displaystyle{\exp \left[\frac{1}{2} \textbf{z}^T \textbf{A}_k \textbf{z} {+} \textbf{z}^T \textbf{B}_k \textbf{w} {+} \frac{1}{2} \textbf{w}^T \textbf{A}'_k \textbf{w} {+} \textbf{a}_k^T\textbf{z} {+} \textbf{b}_k^T\textbf{w}\right ]} = C_k~\displaystyle{\exp \left[\frac{1}{2} \textbf{u}^T M_k \textbf{u} {+} \textbf{h}_k^T \textbf{u}\right]}
\end{equation}

\noindent Where we denote $\textbf{u}= [\textbf{z}~\textbf{w}]^T$, $M_k = \begin{bmatrix}
A_k 
& B_k \\
B_k^T & A_k'
\end{bmatrix} $ and $\textbf{h}_k = [\textbf{a}_k ~ \textbf{b}_k]^T$. A well known approach in quantum optics due to Dodonov and Man'ko \cite{dodonov2003theory,PhysRevA.50.813} states that the latter can be expanded in terms of Hermite polynomials in the following manner

\begin{equation}
    \mathcal{K}_{k}(\textbf{z}, \textbf{w}) =  C_k~\displaystyle{\exp \left[\frac{1}{2} \textbf{u}^T M_k \textbf{u} {+} \textbf{h}_k^T \textbf{u}\right] = C_k \sum_{\textbf{m},\textbf{n}\geq 0} H_{\textbf{mn}}(M_k, \textbf{h}_k) \frac{\textbf{z}^{\textbf{m}} \textbf{w}^{\textbf{n}}}{\textbf{m}!\textbf{n}!} } 
\label{eq:dodonov}
\end{equation}

\noindent Now comparing the coefficients of the two expansions in Eq.~\eqref{eq:fockall} and Eq.~\eqref{eq:dodonov} immediately gives $(\sigma_k)_{\textbf{mn}}$ as  

\begin{equation}
    (\sigma_k)_{\textbf{mn}} = \displaystyle{\frac{C_k}{\sqrt{\textbf{m}!\textbf{n!}}} H_{\textbf{mn}}(M_k, \textbf{h}_k)}
\end{equation}

\noindent Finally, we have to find the normalization constant $C_k=\langle \textbf{0}|\sigma_k|\textbf{0}\rangle$. If we assume $\sigma_k$ has the first moment $\textbf{d}_k$ and covariance matrix $V_k$, then 
\begin{equation}
    C_k = \displaystyle{\frac{2^N \exp[-\frac{1}{2} \textbf{d}_k^T (V_k + \mathbb{I}_{2N})^{-1}\textbf{d}_k]}{\sqrt{\det\left[V_k + \mathbb{I}_{2N}\right]}}}
\end{equation}
\noindent Thus, putting everything together, the Barankin matrix elements are given as 

\begin{equation}
[\bm{Q}]_{kl}  {=} \displaystyle{{\frac{2^{2N{+}1} \exp\left[-\frac{1}{2} \textbf{d}_k^T (V_k {+} \mathbb{I}_{2N})^{{-1}}\textbf{d}_k {-}\frac{1}{2} \textbf{d}_l^T (V_l {+} \mathbb{I}_{2N})^{{-1}}\textbf{d}_l \right]}{\sqrt{\det\left(V_k + \mathbb{I}_{2N}\right) \det\left(V_l + \mathbb{I}_{2N}\right)}}}\sum_{\textbf{m},\textbf{n}} \frac{H_{\textbf{mn}}(M_k,\textbf{h}_k) H_{\textbf{nm}}(M_l,\textbf{h}_l) }{\textbf{m}!\textbf{n}! \left(\lambda_\textbf{m} + \lambda_{\textbf{n}}\right)}}
\end{equation}

\noindent The above is the requisite analytical expression of Barankin matrix elements. However, the sum above must be shown to converge. In the appendix we show a sufficiency condition for convergence of diagonal elements $\bm{Q}_{kk}$ in terms of covariance matrix $V_k$ in this basis, i.e., the Williamson-diagonalised basis of the physical state $\rho$. We call this the admissibility criterion and it is given as 
\begin{equation}
    V_k ~< ~ \bigoplus_{j=1}^N  \coth\left(\frac{1}{4T_j}\right)\mathbb{I}_2
\label{eq:admissibility}
\end{equation}

\noindent Now notice that generally the Hermite polynomials tend to converge quite slowly, thus one has to be careful about truncating the Fock state too early. Thus, we would like to simplify the above double sum into a more tractable expression. To do so, let us now start with the Barankin matrix elements 
\begin{equation}
    [\bm{Q}]_{kl} = \frac{2C_k C_l}{\mathcal{Z}} \sum_{\textbf{m},\textbf{n}=0}^{\infty} \frac{ H_{\textbf{mn}}(k)H_{\textbf{nm}}(l)}{\textbf{m}! \textbf{n}! (e^{-\bm{\beta}^T\textbf{m}} + e^{-\bm{\beta}^T\textbf{n}})}
\end{equation}

\noindent where we adopt the shorthand $k$ instead of full arguments $(M_k,\textbf{h}_k)$ for each Hermite term, $\bm{\beta}=[1/T_1~1/T_2 \cdots 1/T_N]^T$ and $\mathcal{Z}=\Pi_j (1-q_j)$. For further simplicity, we assume only zero-displacement cases $\textbf{h}_k=0$. Now, by rearranging terms, this can be written as 
\begin{equation}
      \displaystyle{[\bm{Q}]_{kl} = \frac{C_k C_l}{\mathcal{Z}} \sum_{\textbf{m},\textbf{n}=0}^{\infty} \frac{ H_{\textbf{mn}}(k)H_{\textbf{nm}}(l)~\textrm{sech}\left[\frac{\bm{\beta}^T(\textbf{n}-\textbf{m})}{2}\right]}{\textbf{m}! \textbf{n}! e^{-\frac12\bm{\beta}^T(\textbf{m}+\textbf{n})}}}
\end{equation}

\noindent Now, recalling the Fourier transform of $\textrm{sech}(\bullet)$, we write

\begin{align}
      [\bm{Q}]_{kl} &= \frac{C_k C_l}{\mathcal{Z}} \sum_{\textbf{m},\textbf{n}=0}^{\infty} \left[\frac{ H_{\textbf{mn}}(k)H_{\textbf{nm}}(l)}{\textbf{m}! \textbf{n}! e^{-\frac12\bm{\beta}^T(\textbf{m}+\textbf{n})}} \int_{-\infty}^{\infty}~\frac{dt e^{it\bm{\beta}^T(\textbf{n}-\textbf{m})}}{\cosh(\pi t)} \right]\\
    &= \frac{C_k C_l}{\mathcal{Z}} \sum_{\textbf{m},\textbf{n}=0}^{\infty} \left[\frac{ H_{\textbf{mn}}(k)H_{\textbf{nm}}(l)}{\textbf{m}! \textbf{n}!} \int_{-\infty}^{\infty}~\frac{dt}{\cosh(\pi t)} \prod_{j=1}^{N}
\left(\frac{e^{-it/T_j}}{\sqrt{q_j}}\right)^{m_j}
\left(\frac{e^{it/T_j}}{\sqrt{q_j}}\right)^{n_j}\right]\\
&=  {\int}_{-\infty}^{\infty} \frac{dt }{\cosh(\pi t)} \left[\frac{C_k C_l}{\mathcal{Z}} \sum_{\textbf{m},\textbf{n}} \frac{ H_{\textbf{mn}}(k)H_{\textbf{nm}}(l)}{\textbf{m}! \textbf{n}!}  \prod_{j=1}^{N}
\left(\frac{e^{-it/T_j}}{\sqrt{q_j}}\right)^{m_j}
\left(\frac{e^{it/T_j}}{\sqrt{q_j}}\right)^{n_j}\right] \\
&= \int_{-\infty}^{\infty} \frac{dt}{\cosh (\pi t)} F_{kl}(t)
\label{eq:intermediate}
\end{align}

\noindent This form of $F_{kl}$ looks complicated, but we can simplify it further. Transforming $H_{\textbf{mn}}$ by $L{=}\textrm{diag}\left[\lbrace\frac{e^{-it/T_j}}{\sqrt{q_j}}\rbrace, \lbrace \frac{e^{it/T_j}}{\sqrt{q_j}}\rbrace \right]$, we get $H_{\textbf{mn}}(LM_kL^T)= \prod_{j=1}^{N}
\left(\frac{e^{-it/T_j}}{\sqrt{q_j}}\right)^{m_j}
\left(\frac{e^{it/T_j}}{\sqrt{q_j}}\right)^{n_j}H_{\textbf{mn}}(k)$. Exchanging indices, $H_{\textbf{nm}}(M_k){=}H_{\textbf{mn}}(JM_kJ^T)$ where $J{=}\textrm{adiag} [\mathbb{I}_N, \mathbb{I}_N]$. Collecting terms, 
\begin{equation}
    \displaystyle{F_{kl} = \frac{C_k C_l}{\mathcal{Z}} \sum_{\textbf{m},\textbf{n}=0}^{\infty} \frac{ H_{\textbf{mn}}(LM_kL^T)H_{\textbf{mn}}(JM_lJ^T)}{\textbf{m}! \textbf{n}!} = \frac{C_k C_l}{\mathcal{Z}} \frac{1}{\sqrt{\det(\mathbb I_{2N}{-}LM_kL^T JM_lJ^T)}}}
\end{equation}

\noindent where the last identity is simply the generalized Mehler's formula\cite{mehler1868ueber,kibble1945extension, slepian1972symmetrized}. Thus, the final analytical expression of Barankin matrix elements for a multimode Gaussian probe can be put as 
\begin{equation}
    [\bm{Q}]_{kl} = \frac{C_k C_l}{\mathcal{Z}} \int_{-\infty}^{\infty} \frac{dt}{\cosh (\pi t) \sqrt{\det(\mathbb I_{2N}{-}LM_kL^T JM_lJ^T)}}
\label{eq:general_multimode_best_expression}
\end{equation}

\noindent This is a remarkable simplification and the main result of this paper. In cases of physical interest, this integral may be written in terms of special functions or sometimes can even be evaluated in closed form outright.

 \section{Gaussian symmetric Barankin bounds for single-mode and two-mode metrology}

\subsection{Single-mode Gaussian Thermometry}

Let us first discuss single-mode Gaussian thermometry in the Barankin picture. This is the simplest non-trivial problem. For simplicity, let us further set oscillator frequency $\omega=1$ and $k_B{=}\hbar = 1$. The encoded state $\rho(T){=} (1{-}e^{-\frac{1}{T}})\sum_{n} e^{-\frac{n}{T}} |n\rangle\langle n|$ is given at temperature $T$. The $M$ test-states are also thermal at temperatures $\lbrace T_l\rbrace$ for $l\in{0,M}$ with $\rho(T_l){=} (1{-}e^{-\frac{1}{T_l}})\sum_{n} e^{-\frac{n}{T_l}} |n\rangle\langle n|$. Thus, there is no Gaussian unitary required to diagonalize either the test or the actual encoded state and the Barankin matrix elements are explicitly given as 

\begin{equation}
    [\bm{Q}]_{kl} = \frac{(1-e^{-1/T_k})(1-e^{-1/T_l})}{(1-e^{-1/T})(1-e^{\frac{1}{T}-\frac{1}{T_k}-\frac{1}{T_l}})}, \textrm{where} ~ \frac{1}{T_k}{+} \frac{1}{T_l}> \frac{1}{T} \forall k,l
\end{equation}

Before discussing further let us note the above already puts a restriction on the choice of test points, none of the test points should exceed $2T$. Let us now focus on specific cases. 

\paragraph{Single test point}

Let us first concentrate on the case of a single test-point ($M=1$), also known in estimation literature as the Hammersley-Chapman-Robbins (HCR) limit. Here, the Barankin matrix is a single number and consequently, the Quantum Barankin bound for estimating true temperature $T$ with a single test temperature $T'$ reads

\begin{equation}
\left(\textrm{Var}[T]\right)_{\textrm{Barankin}} = \sup_{0\leq T' \leq 2T}
\quad (T'-T)^2
\frac{
(1-e^{-1/T})(e^{-1/T}-e^{-2/T'})
}{
(e^{-1/T}-e^{-1/T'})^2
} = \sup_{T'} B(T,T') 
\end{equation}

Since the Lyapunov equation above approaches the SLD Lyapunov equation  when $T'\rightarrow T$, a useful consistency check is to calculate  $\lim_{T'\rightarrow T}B(T,T'){=}4T^4\sinh^2(\frac{1}{2T})$. Indeed, this is the same as the Cramer-Rao variance \cite{Cenni_2022}. \\

\noindent Now to calculate the Barankin bound, we solve $\frac{\partial B(T,T')}{\partial T'}=0$ and obtain the following transcendental equation for $T'$

\begin{equation}
2\sinh\left(\frac{T-T'}{2TT'}\right)
\sinh\left(\frac{2T-T'}{2TT'}\right) = \frac{T-T'}{T'^2} \sinh\left(\frac{1}{2T'}\right).
\label{eq:transcendental_singlemode}
\end{equation}

\begin{figure}
    \centering
    \includegraphics[width=\linewidth]{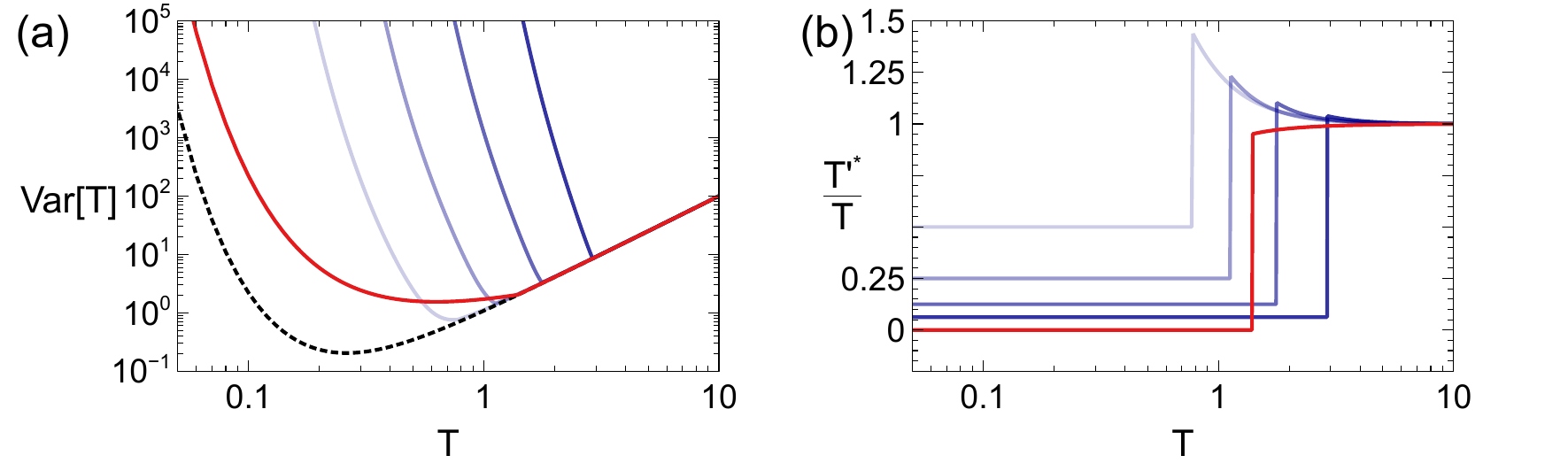}
    \caption{\textbf{Barankin Bound for Single-mode Gaussian Thermometry.} (a) Variance of CRB estimator (dotted black), optimal Barankin estimator for single/two test-point (solid red/blue) against temperature $T$. (b) Optimal test-point against $T$ for single/two test-points (solid red/blue). For two-test points, the color gradient represents cutoff $\chi$ on the lower bound placed on to test-point temperature as $\chi T$. $\chi{=}\frac12$ is the faintest blue followed by $\chi=\frac14, \frac18, \frac{1}{16} (\textrm{darkest blue})$. For the two test-point case, the test point always hugging $T_{\textrm{cut}}$ has not been shown. }
    \label{fig:thermometry}
\end{figure}

Remarkably, as Fig.~\ref{fig:thermometry} shows, the optimal test temperature $T'=T'^{*}$ solving the Eq.~\eqref{eq:transcendental_singlemode} approaches and stays near absolute zero up to the true temperature $T\approx 1.397$ and then discontinuously jumps to $T'^{*}\approx 0.951 T$ before slowly approaching $T'^* \rightarrow T$ for higher temperatures. The latter also means that in the high-temperature limit, the Barankin variance approaches the CRB variance. By doing a perturbation expansion at the high-temperature limit, we find the following expressions for the optimal temperature and the corresponding Barankin bound 

\begin{align}
    T'^* &= T - \frac{1}{12 T} + \mathcal{O}\left(\frac{1}{T^3}\right) + \cdots \\
    \left(\textrm{Var}[T]\right)_{\textrm{Barankin}} &=  \left[ 1+ \frac{1}{144T^2}+ \mathcal{O}\left(\frac{1}{T^6} \right)+ \cdots \right]\left(\textrm{Var}[T]\right)_{\textrm{CRB}}
\end{align}

In the low-temperature regime $T\ll1$, we can see from Fig.~\ref{fig:thermometry} that the optimal test temperature $T'^* \rightarrow 0$. Here, the Barankin bound reads
\begin{equation}
  \left(\textrm{Var}[T]\right)_{\textrm{Barankin}} = T^2 (e^{1/T}-1) = \frac{1}{T^2} \frac{1}{1-e^{-1/T}}\left(\textrm{Var}[T]\right)_{\textrm{CRB}} \approx \frac{1}{T^2} \left(\textrm{Var}[T]\right)_{\textrm{CRB}}
\end{equation}

In other words, in the low temperature regime, the Barankin bound is higher than the SLD-based CRB bound by a factor of $\frac{1}{T^2}$. This is the cost of constraining the estimator to be unbiased at one additional test temperature. \\

\paragraph{Two test points $(M=2)$}

Let us assume there are two test temperatures $T'$ and $T'' (< T' ~ \textrm{wlog})$. The Barankin matrix can be explicitly diagonalized with optimality conditions worked out as above. However, if we merely set $T''\rightarrow 0$, then a lower bound to $\left(\textrm{Var}[T]\right)_{\textrm{Barankin}}$ is obtained as   \\

\begin{equation}
    \left(\textrm{Var}[T]\right)_{\textrm{Barankin}} \geq T^2 (e^{1/T}-1) + \phi(T,T')
\end{equation}

\noindent where \[\phi(T,T') = \frac{e^{\frac{1}{T'}} \sinh\left(\frac{1}{2T}\right) \sinh\left(\frac{2T - T'}{2TT'}\right)}{\sinh^2\left(\frac{T - T'}{2TT'}\right)} \left[ (T' {-} T)\cosh\left(\frac{T {-} T'}{2TT'}\right) {+} (T'{+} T)\sinh\left(\frac{T - T'}{2TT'}\right) \right]^2. \]

\noindent Notice first term is the single-test point Barankin bound when the test temperature was set near zero. Now if we choose the other test point $T'$ to also be set near zero, then upto leading order, $\phi(T,T') \to 
\left(1-e^{-1/T}\right) T'^2e^{2/T'}$. Thus, collectively, $\left(\textrm{Var}[T]\right)_{\textrm{Barankin}}$ is bounded below by 
\begin{equation}
        \left(\textrm{Var}[T]\right)_{\textrm{Barankin}} \geq T^2 (e^{1/T}-1) + \left(1-e^{-1/T}\right) T'^2e^{2/T'} 
\label{eq:twomode}
\end{equation}

\noindent As test points $T', T''\to 0$, the right hand bound blows up for any arbitrary $T$. Since taking more test points constrains the estimator even more, we end up with the following general no-go theorem for Gaussian Thermometry. \\

\textbf{Theorem.--}\emph{It is impossible to obtain a finite overall Barankin bound for the single-mode Gaussian thermometry problem with two or more test points at unrestricted locations.} \\

\noindent Nonetheless, if we artificially constrain the test temperatures within a lower cutoff $T_{\textrm{cut}}=\chi T$, we may find finite Barankin bounds. Indeed, Fig.~\ref{fig:thermometry} shows that these Barankin bounds diverge at increasingly sharper cutoffs $\chi$. Fig.~\ref{fig:thermometry} also reveals another important phenomenon for two test-points in this scenario. While one optimal test-point always hugs the cutoff temperature $T_{\textrm{cut}}$, the other optimal test-point undergoes a sudden transition to another temperature at a threshold physical temperature similar to the single test-point case. At the high-temperature limit, as expected the other optimal test temperature tends to $T$ and the CRB bound for variance is recovered.

% \subsection{Single-mode Gaussian Displacement Sensing}

% Let us now consider single-mode Gaussian displacement sensing where the initially thermal state $\tau_T=(1-q)\sum_{n=0}^{\infty}q^n|n\rangle\langle n|$ with $q=e^{-1/T}$ is displaced along the position co-ordinate by an amount $y$, i.e., the encoded state is $\rho(y){=}D(y) \tau_T D^\dagger(y)$ where displacement operator $D(y){=}\exp[y a^\dagger{-}ya]$. Our goal is to estimate $y$. Now, we let the test points be taken at $y_k'{=} y {+} \Delta_k$. i.e., the test states are $\rho_k=D(y'_k)\tau_TD^{\dagger}(y'_k)$. In the transformed basis, $\sigma_k=D(\Delta_k)\tau_T D^\dagger(\Delta_k)$. Unlike the squeezed-thermal phase-estimation problem, the actual and test states have identical covariance matrices and differ only in their first moments.

\subsection{Single-mode Gaussian Phase Estimation}

Let us now focus on single-mode squeezed thermal state probe prepared as $\rho_0(r,T)=S(r) \tau_TS^{\dagger}(r)$, where $\tau_T= (1-e^{-1/T)}\sum_n e^{-n/T}|n\rangle\langle n|$ and $S(r)$ is the squeezing operator with real squeezing parameter $r$. For encoding the phase $\theta$, one applies a unitary rotation $R(\theta)$ to obtain the encoded state

\begin{equation}
    \rho_\theta = R(\theta)S(r)\tau_T S^{\dagger}(r)R^{\dagger}(\theta)
\end{equation}

\noindent Now, if the true encoded parameter is $\theta$ and the test-points are $\lbrace\theta'_k{=}\theta{+}\Delta_k\rbrace$ at which the Barankin estimator is constrained to be unbiased, then the $k$-th transformed test state $\sigma_k$ is given by 

\begin{equation}
    \sigma_k = \bigg( S^{\dagger}(r) R(\Delta_k) S(r) \bigg) \tau_T \bigg( S^{\dagger}(r) R(\Delta_k)^\dagger S(r) \bigg)
\end{equation}

\noindent By explicitly putting $S(r)=\begin{bmatrix}
    e^{r} & 0\\
    0 & e^{-r}\end{bmatrix}$ and $R(\Delta_k)=\begin{bmatrix}
        \cos \Delta_k & \sin \Delta_k \\
        -\sin \Delta_k & \cos \Delta_k 
    \end{bmatrix}$, we obtain the first two moments of  $\sigma_k$ as 

\begin{equation}
    \textbf{d}_k = 0; ~ V_k = \displaystyle{\coth\left(\frac{1}{2T} \right)\begin{bmatrix}
         \cos^2 \Delta_k {+} e^{-4r} \sin^2 \Delta_k &  -2\sinh(2r) \sin \Delta_k \cos \Delta_k \\
         -2\sinh(2r) \sin \Delta_k \cos \Delta_k & \cos^2 \Delta_k {+} e^{4r} \sin^2 \Delta_k
    \end{bmatrix}}
\end{equation}

\noindent Now, the corresponding Bargmann Kernel for the $k$-th test point is given by

\begin{equation}
    \mathcal{K}_{\Delta_k}(z,w) = C_k \exp\left[\frac{A_k}{2}z^2+ B_k zw + \frac{A_k^*}{2} w^2 \right] = C_k \sum_{m}\sum_n \frac{H_{mn}(k) z^mw^n}{m! n!}
\end{equation}
where $H_{mn}$ are the Hermite polynomials introduced before and \[A_k = - 2\sin \Delta_k \coth\left(\frac{1}{2T}\right)\frac{\sinh(4r)\sin \Delta_k + 2i\sinh(2r) \cos \Delta_k}{1+\coth^2\left(\frac{1}{2T}\right) + 2\coth\left(\frac{1}{2T}\right)\left[\cos^2\Delta_k + \cosh(4r)\sin^2\Delta_k \right]},\] \[
    B_k = \frac{\coth^2\left(\frac{1}{2T}\right)-1}{1+\coth^2\left(\frac{1}{2T}\right) + 2\coth\left(\frac{1}{2T}\right)\left[\cos^2\Delta_k + \cosh(4r)\sin^2\Delta_k \right]},\] and \[C_k = \frac{2}{\sqrt{1+\coth^2\left(\frac{1}{2T}\right) + 2\coth\left(\frac{1}{2T}\right)\left[\cos^2\Delta_k + \cosh(4r)\sin^2\Delta_k \right]}}.\] 

\noindent Putting terms together, we end up with the following analytical expression for the Barankin-matrix elements

\begin{equation}
    [\bm{Q}]_{kl} = \frac{2C_k C_l}{1-e^{-1/T}} \sum_{m=0}^{\infty}\sum_{n=0}^{\infty} \frac{ H_{mn}(k)H_{nm}(l)}{m! n! (e^{-m/T}+e^{-n/T})}
\end{equation}

\begin{figure}[htbp]
    \centering
    \includegraphics[width=\linewidth]{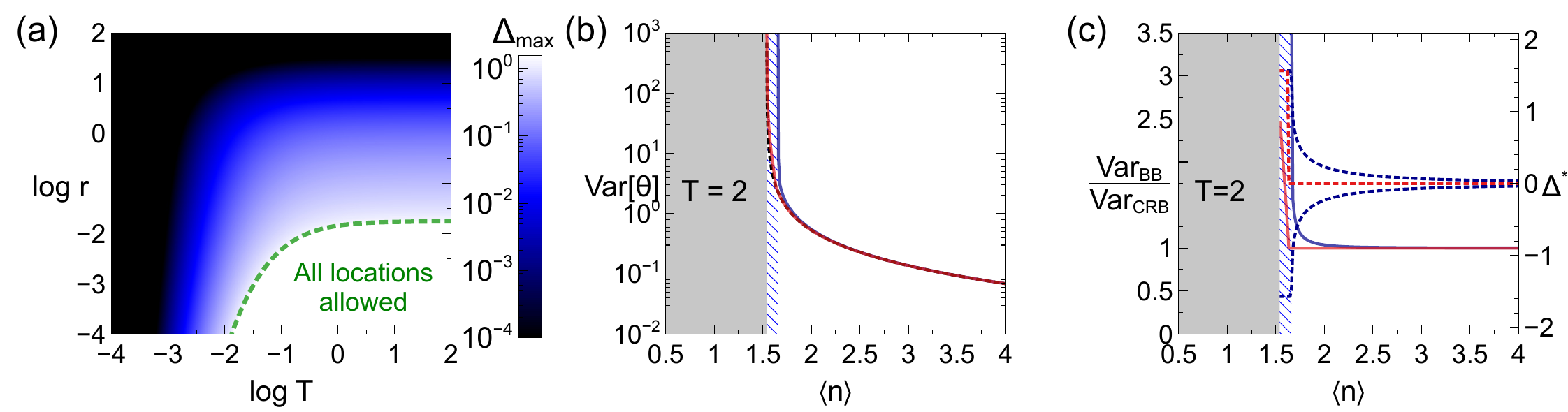}
    \caption{\textbf{Barankin Bound for Single-mode Gaussian Phase Estimation.} (a) Maximum admissible region $\Delta_{\max}$ against squeezing $r$ and temperature $T$. (b) Variance of CRB estimator (dotted black), optimal Barankin estimator for single/two test-point (solid red/blue) against mean-photon number $\langle n\rangle$ which includes thermal as well as squeezing generated photons. (c) Ratio of Barankin Variance and CRB variance for single/two test point (solid red/blue; left axis) and optimal separation of test points $\Delta^*$ from true values for single/two test points (dotted red/blue; right axis) against squeezing $r$. For (b) and (c), $T=2$. The blue hatched region is where Barankin bound diverges for two test points.}
    \label{fig:phase_estimation}
\end{figure}

\noindent However, the above double-sum has to be subject to the admissibility condition in Eq.~\eqref{eq:admissibility} which in this case reduces to

\begin{equation}
\big|\sin \Delta_{k} \big| <  \frac{1}{\sinh(2r)\sqrt{8 \cosh^2(\frac{1}{4T})\cosh(\frac{1}{2T})}}
\end{equation}
\noindent required to hold for all $k$ and is in fact both necessary and sufficient (see appendix for a proof). If this condition is not met, then the Barankin matrix elements themselves diverge. This means a non-trivial finite Barankin bound can not be found in such cases. Concretely, $(\textrm{Var})_{\textrm{Barankin}}$ vanishes for such test-points $\theta'_k$ rather than increase unboundedly like cases previously discussed. Thus, before proceeding further, we discuss the implications of the admissibility condition above in more detail. Firstly, this condition mandates the test-points should be taken close to the true ground-truth parameter value $\theta$. Secondly, the maximum allowed separation between test-points and the true parameter value shrinks for increased squeezing $r$. For large squeezing $r$, this leaves the admissible region from which to choose test-points exponentially narrow, at which regime the problem effectively becomes of local estimation and the Barankin-bound tends towards the QFI based Cramer-Rao bound anyway. Thirdly, the maximum allowed separation shrinks exponentially fast at the $T\to0$ limit, i.e., when the probe is prepared in almost a single-mode squeezed vacuum state. This is consistent with the proposition proved earlier that pure states are not faithful in the Barankin picture. At the opposite limit of high temperatures $T\gg 1$, the admissibility condition reduces to $\big|\sin \Delta_{k} \big| {<}  1/\sqrt{8 \sinh^{2}(2r)}$ which allows us to choose the test-points arbitrarily distant from the true value, i.e., $\Delta_k \in [0,2\pi]$ so long as $r<0.1733$. The maximum allowed separation is plotted as a heatmap against parameters $(r,T)$ in Fig.~\ref{fig:phase_estimation}(a) and it can be immediately seen that for large regions outside the high-temperature regime, the maximum allowed separation is extremely low, i.e., the Barankin bound approaches the SLD-based Cramer-Rao bound. The critical squeezing $r_{\textrm{adm}}$ below which all $\Delta_k$'s are allowed is given by 
\begin{equation}
    r_{\textrm{adm}} = \textrm{arcsinh}\dfrac{\sqrt{8\cosh^2\left(\dfrac{1}{4T}\right) \cosh \left(\dfrac{1}{2T}\right)}}{2}
\end{equation}\\

\noindent Coming back to the analytical expression above for Barankin matrix elements, a more convenient and fast-converging form involving only a single sum is given below (see appendix for a full derivation). 

\begin{equation}
[\bm{Q}]_{kl}
={}2P_{kl}\sqrt{a_{kl}}
\Bigg[
K(a_{kl}^2) +4\sum_{\mu=0}^{\infty}(-1)^\mu
\operatorname{Re}\Big[
\Pi\left(
a_{kl}e^{-\frac{2\mu+1}{T} + i\delta_{kl}}
,  a_{kl}^2
\right)
-K(a_{kl}^2)
\Big]
\Bigg].
\label{eq:ellipticintegral}
\end{equation}

\noindent where $K(\bullet)$ and $\Pi(\bullet, \bullet)$ are elliptic integrals of the first and third kind, and the corresponding arguments are given by  

\begin{equation}
\begin{array}{ll}
a_{kl} = \xi_{kl} {-} \sqrt{\xi_{kl}^2-1} \\
\xi_{kl} = 
\frac{\frac14\textrm{sech}^2\left(\frac1{2T}\right)
+2\cosh\left(\frac1T\right)
\sinh^4(2r)\sin^2\Delta_k\sin^2\Delta_l}{ 2\sinh^2(2r)|\sin\Delta_k\sin\Delta_l| \sqrt{
[1{+}\sinh^2(2r)\sin^2\Delta_k]
[1{+}\sinh^2(2r)\sin^2\Delta_l] 
}}  \\
P_{kl}=
\frac{\operatorname{sech}(1/2T)}
{2\pi[\sinh^4(2r)\sin^2\Delta_k \sin^2\Delta_l (1+\sinh^2(2r)\sin^2\Delta_k)(1+\sinh^2(2r)\sin^2\Delta_l)]^{1/4}}  \\
\delta_{kl} = \arctan\left[
\frac{\cot\Delta_l}{\cosh(2r)}
\right]-\arctan\left[
\frac{\cot\Delta_k}{\cosh(2r)}
\right] 
\end{array}
\end{equation} \\

\paragraph{Single test point $(M=1)$}

As a concrete example, let us focus on a single test point $\theta'= \theta+\Delta$ at which the Barankin estimator is constrained to be unbiased. Concretely, the Barankin variance is given by 
\begin{equation}
    (\textrm{Var}[\theta])_{\textrm{Barankin}} = \sup_{\Delta}  \frac{\Delta^2}{\left(\frac{\displaystyle\sqrt a \left[
K(a^2)
{+}4\sum_{\mu=0}^{\infty}(-1)^\mu
\left(
\Pi(ae^{-\frac{2\mu + 1}{T}}, a^2)
{-}K(a^2)
\right)
\right] }
{\displaystyle\pi\operatorname{cosh}\left(\frac{1}{2T}\right)|\sinh(2r)\sin\Delta|\sqrt{1 + \sinh^2(2r)\sin^2\Delta}}\right)
 - 1} 
\label{eq:singletestbarankin_qpe}
\end{equation}

\noindent with $a$ being given previously and the supremum over $\Delta$ performed within the admissible regime. Now, let us first work out the limit of weak squeezing. Notice that at exactly $r=0$ the rotated thermal state has zero QFI \cite{} since the rotation operator $e^{i\theta a^{\dagger}a}$ commutes with the thermal state diagonal in the Fock-basis. Thus, for a meaningful comparison we must take the limit $r\to 0$. Setting this limit to Eq.~\eqref{eq:singletestbarankin_qpe} above, we report the following result in the weak squeezing limit 

\begin{equation}
   \lim_{r\to 0} \displaystyle{\frac{(\textrm{Var}[\theta])_{\textrm{Barankin}}}{(\textrm{Var}[\theta])_{\textrm{CRB}}}} = \sup_{\Delta}\displaystyle{\frac{\Delta^2}{\sin ^2\Delta}} = \displaystyle{\frac{\pi^2}{4} \approx 2.4674}~ \textrm{at} ~ \Delta \to \displaystyle{\frac{\pi}{2}}
\end{equation}

\noindent Notice that this ratio does not depend on the temperature $T$. Now we move onto the general situation where $r$ and $T$ are finite.  Remarkably, as Fig.~\ref{fig:phase_estimation}(b) reveals, the optimal separation is binary - either $\Delta {\to} 0$ or $\Delta {\to} \pi/2$. In the former case, the Barankin bound is identical to the Cramer-Rao bound. In the latter case, as our subsequent numerics in Fig.~ \ref{fig:phase_estimation} shows for an arbitrary temperature $T{=}2$, the ratio between variances of the Barankin and the Cramer-Rao estimators smoothly interpolates from the $\pi^2/4$ limit at weak squeezing to unity at a threshold squeezing value $r^*$ where the optimal separation flips from $\Delta \to \pi/2$ to $\Delta \to 0$. 

\paragraph{Two test points $(M=2)$}

Now, we focus on two test-points at $\theta'{=}\theta{+}\Delta_1$ and $\theta''{=}\theta{+}\Delta_2$. In the weak-squeezing limit of $r\to0$, from the expression of Barankin matrix elements in Eq.~\eqref{eq:ellipticintegral}, we can work out the ratio between Barankin and Cramer-Rao estimators as

\begin{equation}
\lim_{r\to0}
\displaystyle{\frac{(\textrm{Var}[\theta])_{\textrm{Barankin}}}{(\textrm{Var}[\theta])_{\textrm{CRB}}}}= \sup_{\Delta_1, \Delta_2}
\frac{
\displaystyle
\frac{\Delta_1^2}{\sin^2\Delta_1}
+\frac{\Delta_2^2}{\sin^2\Delta_2}
-\frac{
2\Delta_1\Delta_2
\cos(\Delta_1-\Delta_2)
}{
\sin\Delta_1\sin\Delta_2
}
}{
\sin^2(\Delta_1-\Delta_2)
}
\end{equation}

\noindent Notice that this ratio also does not depend on the temperature $T$. When the test points are located symmetrically, i.e., $\Delta_1=-\Delta_2=\Delta$, the corresponding ratio becomes 

\begin{equation}
\lim_{r\to0} \displaystyle{\frac{(\textrm{Var}[\theta])_{\textrm{Barankin}}}{(\textrm{Var}[\theta])_{\textrm{CRB}}}}= \sup_{\Delta} \displaystyle{\frac{\Delta^2}{\sin ^2\Delta \cos^2 \Delta}} = \displaystyle{\frac{\pi^2}{4\epsilon^2}}~ \textrm{at} ~ \Delta = \displaystyle{\frac{\pi}{2}-\epsilon} ~, \epsilon \to 0
\end{equation}

\noindent Thus, even in the weak squeezing limit (as opposed to no-squeezing limit, in which the Cramer-Rao variance also diverges for reason stated earlier) the Barankin bound blows up. In the other limit of high squeezing, as Fig.~\ref{fig:phase_estimation}(c) shows, for increasing squeezing $r$, the Barankin variance smoothly converges to the Cramer-Rao variance. Unlike for the single test-point case, this convergence happens asymptotically and not for a threshold squeezing value $r^*$. However, one may prove a far more remarkable result, that even for finite squeezings, up to $r\leq r_{\textrm{adm}}$, i.e., so long as the admissible region encompasses every $\Delta_k\in(0,2\pi)$, the maximum Barankin variance diverges with two test-points.  \\

\textbf{Theorem.--}\emph{If the squeezing $r<r_{\textrm{adm}}$, i.e., full range of test-points are admissible, then the maximum Barankin variance for two test points always diverges for single-mode Gaussian phase estimation.} \\

\emph{Proof.--} We assume $r<r_{\textrm{adm}}$, thus the full range of locations of $(\Delta_1,\Delta_2)$ is available for taking the supremum over test point locations. Now we consider two test-points symmetrically located at $\Delta_1 = -\Delta_2=\pi/2$. For this, from definition, the Barankin variance is shown to be given by 
\begin{equation}
    (\textrm{Var}[\theta])_{\textrm{Barankin}} = \frac{2\Delta^2}{\bm{Q}_{11}-\bm{Q}_{12}} = 2\Delta^2/\left( 
\sum_{m,n=0}^{\infty}
\frac{
|(\sigma_+)_{mn}-(\sigma_-)_{mn}|^2
}{
\lambda_m+\lambda_n
} \right)
\end{equation}
\noindent where subscripts $\pm$ refer to test point locations at $\pm \pi/2$. Now notice that thermal state and the squeezing, both commute with the parity operator, i.e., for the true squeezed thermal probe state $\rho_0$, $e^{-i\pi a^\dagger a}\rho_0  e^{i\pi a^\dagger a}{=}\rho_0$. The phase encoded probe state $\rho_\theta$ thus satisfies $\rho_\theta=\rho_{\theta+\pi}$. Now, the two test states are located at $\theta_\pm{=}\theta{\pm}\pi/2$, thus $\rho_{\theta+\pi/2}{=}\rho_{\theta-\pi/2}$, i.e., two test states are in fact physically identical. Therefore, their Williamson diagonal representations are also identical. Thus the denominator $(\sigma_+)_{mn}{-}(\sigma_-)_{mn} {=} 0$ for all indices $m,n$ and the Barankin variance diverges. \\

\noindent Thus, Barankin bound divergence may emerge simply due to the pathological phase-aliasing, which arose in this case from parity-invariance of the probe preparation. Indeed, these two pathological test states are really the same physical state and hence can instead be handled as such as a single test state, which always furnishes a finite Barankin bound as we have seen.

\subsection{Two-mode Gaussian Phase Estimation}

Let us now proceed to the canonical two-mode metrology example with squeezed thermal state probe prepared as $\rho_0 (r,T_1,T_2)=S_2(r) (\tau_{T1} \otimes \tau_{T_2}) S_2^{\dagger}(r)$ where thermal states at each mode are defined as before and two-mode squeezing operator $S_2(r)=\exp[r(a_1^\dagger a_2^\dagger - a_1 a_2)]$. Now, the phase $\theta$ to be estimated is encoded in one arm of this prepared probe state such that $\rho(\theta){=} R_1(\theta) \rho_0 (r,T_1,T_2)R_1^{\dagger}(\theta)$ and $R_1(\theta){=}e^{-i\theta a_1^\dagger a_1}$. As like before, the first moment is identically zero. Thus, the phase-encoded covariance matrix of the true probe state is 
\begin{equation}
    V(\theta) {=} \begin{bmatrix}
        R(\theta) & \bm{0}_2 \\
        \bm{0}_2 & \mathbb{I}_2
    \end{bmatrix} \begin{bmatrix}
        (\nu_1 \cosh^2 r {+} \nu_2 \sinh^2r)\mathbb{I}_2 & (\nu_1{+}\nu_2) \sinh r \cosh r~ \sigma_z \\
        (\nu_1{+}\nu_2) \sinh r \cosh r~ \sigma_z & (\nu_2 \cosh^2 r {+} \nu_1 \sinh^2r)\mathbb{I}_2
    \end{bmatrix}\begin{bmatrix}
        R^T(\theta) & \bm{0}_2 \\
        \bm{0}_2 & \mathbb{I}_2
    \end{bmatrix} \nonumber
\end{equation}
\noindent where $\nu_j{=}\coth\left(\frac{1}{2T_j}\right)$,  $\sigma_z {=} \begin{bmatrix}
        1 & 0 \\
        0 & -1
    \end{bmatrix}$ and $R(\theta) {=} \begin{bmatrix}
        \cos \theta & \sin \theta \\
        -\sin \theta & \cos \theta
    \end{bmatrix}$.  Now let us take test-points at $\lbrace\theta'_k{=}\theta+\Delta_k\rbrace$ where the Barankin estimator is constrained to be unbiased. Then the $k$-th test state in the original probe state's Williamson diagonal basis has zero first moment and its covariance matrix $V_k(\Delta_k)$ in this basis is explicitly written as

\begin{align}
V_k(\Delta_k) & = \nu_1 \mathbb{I}_2 \bigoplus \nu_2\mathbb{I}_2 + 
(\nu_1+\nu_2)\sinh(2r)s_k W_k  \\
\textrm{with} ~ W_k &= \begin{bmatrix}
s_k \sinh 2r & 0 & -s_k \cosh 2r & -c_k \\
0 & s_k \sinh 2r & -c_k & s_k \cosh 2r \\
-s_k \cosh 2r & -c_k & s_k \sinh 2r & 0 \\
-c_k & s_k \cosh 2r & 0 & s_k \sinh 2r
\end{bmatrix}
\end{align}
\noindent where $s_k {=} \sin(\Delta_k/2), c_k {=} \cos (\Delta_k/2)$. Now, from the corresponding Bargmann Kernel of the $k$-th test point is concretely given as 

\begin{equation}
   \displaystyle{ \mathcal{K}_{\Delta_k} (\textbf{z},\textbf{w}) = \frac{4 \exp\left[ \gamma_kz_1z_2 + u_{1k} z_1w_1 + u_{2k}z_2w_2 + \gamma_k^*w_1w_2\right]}{\zeta_k}},
\end{equation}

\noindent where $\zeta_k{=}(\nu_1{+}1)(\nu_2{+}1)+2(\nu_1{+}\nu_2)\sinh^22rs_k^2$, $\gamma_k{=}-2(\nu_1{+}\nu_2)\sinh 2r(s_k^2\cosh 2r {+} is_kc_k)/\zeta_k$, $u_{1k}{=}(\nu_1{-}1)(\nu_2{+}1)/\zeta_k$, $u_{2k}{=}(\nu_1{+1})(\nu_2{-}1)/\zeta_k$. In terms of Eq.~\eqref{eq:dodonov}, the arguments for the Hermite polynomials are then given as 
\begin{equation}
    M_k=\begin{bmatrix}
        0 & \gamma_k & u_{1k} & 0 \\
        \gamma_k & 0 & 0 & u_{2k} \\
        u_{1k} & 0 & 0  & \gamma_k^*\\
        0 & u_{2k} & \gamma_k^* & 0 
    \end{bmatrix} ; ~ \textbf{h}_k = \textbf{0}.
\end{equation}
\noindent We have to now plug the above expressions into the general Barankin matrix elements given by Eq.~\eqref{eq:general_multimode_best_expression}. Firstly, after substitution and algebra, we can derive 
\begin{align}
    & \det[\mathbb{I}_4 - LM_kL^TJM_lJ^T] \\
    &= \left(1{-}\frac{u_{1k}u_{1l}}{q_1}{-}\frac{u_{2k}u_{2l}}{q_2}{+} \frac{(u_{1k}u_{2k}{-}|\gamma_k|^2)(u_{1l}u_{2l}{-}|\gamma_l|^2)}{q_1q_2} {-}  \frac{2}{\sqrt{q_1q_2}} \textrm{Re}[\gamma_k\gamma_l^*(q_1q_2)^{it}] \right)^2 \\
    &=(\mathscr{A}_{kl} - 2 \textrm{Re}[\mathscr{B}_{kl}e^{it \ln (q_1 q_2)}])^2
\end{align}
Barankin matrix elements are then simply given as 
\begin{align}
    [\bm{Q}]_{kl} = \frac{16}{(1{-}q_1)(1{-}q_2)\zeta_k\zeta_l} \int_{-\infty}^{\infty} \frac{dt}{\cosh(\pi t) \left( \mathscr{A}_{kl} - 2 \textrm{Re}[\mathscr{B}_{kl}e^{it \ln (q_1 q_2)}]\right)}
\end{align}

\noindent Notice $\mathscr{A}_{kl},\mathscr{B}_{kl}$ are not functions of $t$, thus the denominator of the integrand is simply a hyperbolic cosine multiplied by a constant plus a trigonometric cosine, which can be solved in series form  as given in Gradshteyn and Ryzhik \cite{gradshteyn2014table}. the final form of Barankin elements can now be explicitly written as 

\begin{align}
  [\bm{Q}]_{kl} = \dfrac{16 + 64\displaystyle\sum_{n=1}^{\infty} \left(\dfrac{\mathscr{A}_{kl} {-} \sqrt{\mathscr{A}_{kl}^2 {-} 4|\mathscr{B}_{kl}|^2}}{2|\mathscr{B}_{kl}|}\right)^n \dfrac{(q_1q_2)^{n/2}}{1+(q_1q_2)^n} \cos(n\phi_{kl})}{(1{-}q_1)(1{-}q_2)\zeta_k\zeta_l \sqrt{\mathscr{A}_{kl}^2 - 4 |\mathscr{B}_{kl}|^2}}
\end{align}

\noindent where $\phi_{kl}{=}\arg \mathscr{B}_{kl}$. This is a fast-converging sum of elementary functions and surprisingly, remarkably simpler than the single-mode phase estimation example. The admissibility condition for non-trivial Barankin bounds as per Eq.~\eqref{eq:admissibility} now reads 

\begin{equation}
    \left|\sin \dfrac{\Delta_k}{2}\right| < \dfrac{1}{\sinh(2r)}\sqrt{\dfrac{\sqrt{\nu_1^2-1}\sqrt{\nu_2^2-1}}{(\nu_1 {+} \nu_2) \left[\nu_1 {+}\nu_2{+}\sqrt{\nu_1^2{-}1}+\sqrt{\nu_2^2{-}1} \right]}}
\end{equation}

\noindent In case of equal temperatures $\nu_1{=}\nu_2$, this criterion is exactly the same as the single-mode phase estimation quoted earlier with the admissible phase angles double of that in the single-mode case. As with the single-mode case, this admissibility condition is both necessary and sufficient. The critical squeezing $r_{\textrm{adm}}$ below which all the test-locations $\Delta_k$ are allowed is thus

\begin{equation}
    r_{\textrm{adm}} = \textrm{arcsinh} \dfrac{\sqrt{\dfrac{\sqrt{\nu_1^2-1}\sqrt{\nu_2^2-1}}{(\nu_1 {+} \nu_2) \left[\nu_1 {+}\nu_2{+}\sqrt{\nu_1^2{-}1}+\sqrt{\nu_2^2{-}1} \right]}}}{2}
\end{equation}

% \begin{equation}
%      = \begin{bmatrix}
%         \nu_1{+}\frac{(\nu_1+\nu_2)\sinh^2 (2r)(1{-}\cos\Delta_k)}{2} & 0 & -\frac{(\nu_1{+}\nu_2)\sinh 2r \cosh 2r(1-\cos \Delta_k)}{2} & -\frac{(\nu_1+\nu_2)\sinh 2r}{2}\sin \Delta_k \\
%         0 & \nu_1{+}\frac{(\nu_1+\nu_2)\sinh^2 (2r)(1{-}\cos\Delta_k)}{2} & -\frac{(\nu_1+\nu_2)\sinh 2r}{2}\sin \Delta_k & \frac{(\nu_1{+}\nu_2)\sinh 2r \cosh 2r(1-\cos \Delta_k)}{2} \\
%         -\frac{(\nu_1{+}\nu_2)\sinh 2r \cosh 2r(1-\cos \Delta_k)}{2} & -\frac{(\nu_1+\nu_2)\sinh 2r}{2}\sin \Delta_k  & \nu_2{+}\frac{(\nu_1+\nu_2)\sinh^2 (2r)(1{-}\cos\Delta_k)}{2} & 0 \\
%         -\frac{(\nu_1+\nu_2)\sinh 2r}{2}\sin \Delta_k  & \frac{(\nu_1{+}\nu_2)\sinh 2r \cosh 2r(1-\cos \Delta_k)}{2} & 0 & \nu_2{+}\frac{(\nu_1+\nu_2)\sinh^2 (2r)(1{-}\cos\Delta_k)}{2}
%     \end{bmatrix}
% \end{equation}

\begin{figure}[htbp]
    \centering
    \includegraphics[width=\linewidth]{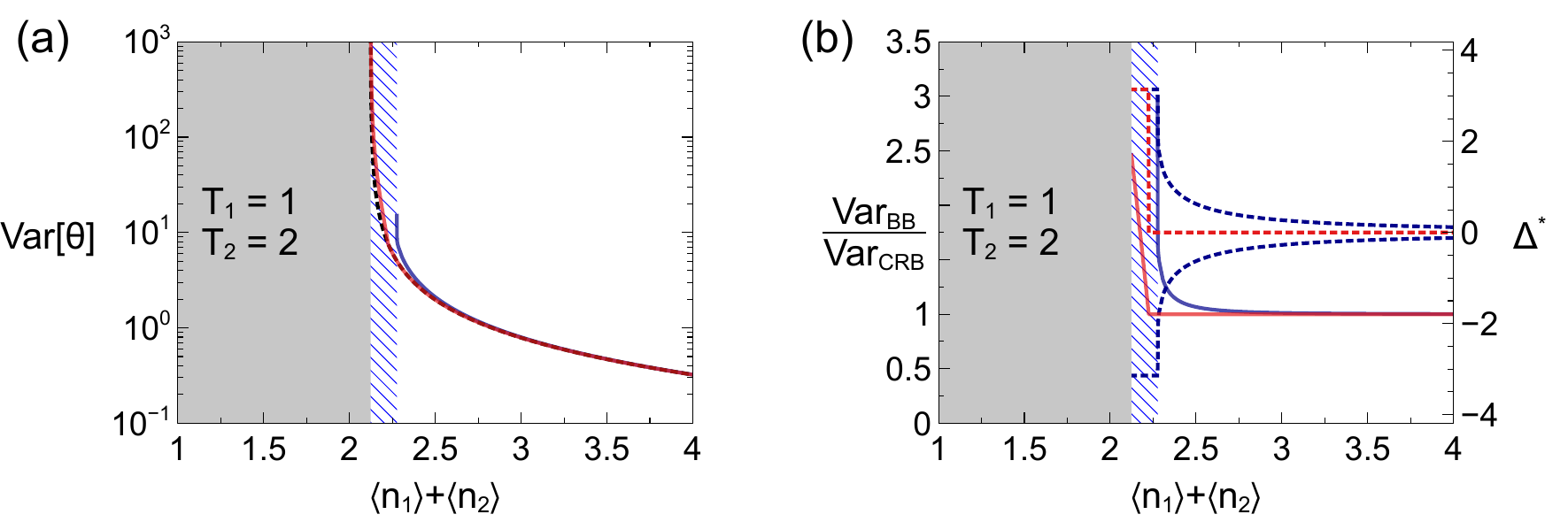}
    \caption{\textbf{Barankin Bound for Two-mode Gaussian Phase Estimation.} (a) Variance of CRB estimator (dotted black), optimal Barankin estimator for single/two test-point (solid red/blue) against total mean-photon number $\langle n_1\rangle + \langle n_2\rangle$ of both modes which includes thermal as well as squeezing generated photons. (b) Ratio of Barankin Variance and CRB variance for single/two test point (solid red/blue; left axis) and optimal separation of test points $\Delta^*$ from true values for single/two test points (dotted red/blue; right axis) against squeezing $r$. $T_1=1, T_2 = 2$. The blue hatched region is where Barankin bound diverges for two test points}
    \label{fig:phase_estimation_two}
\end{figure}

\noindent The results for one and two test-points are deeply analogous to those described for the single-mode phase-estimation case, as depicted in Fig.~\ref{fig:phase_estimation_two} with the same broad features reappearing. For a single test-point, the Barankin variance remains finite throughout and interpolates between $\pi^2/4$ times the Cramer-Rao variance at weak squeezing to converging to the Cramer-Rao variance for stronger squeezing as the admissible region becomes narrower. One may also prove the same theorem we proved for the single-mode phase estimation case, as the two-mode squeezing operator also commutes with the parity operator.  \\

\textbf{Theorem.--}\emph{If the squeezing $r<r_{\textrm{adm}}$, i.e., full range of test-points are admissible, then the maximum Barankin variance for two test points always diverges for two-mode Gaussian phase estimation.} \\

\noindent The proof again follows the exact path laid down previously. 

\section{Conclusions}

The results presented in this paper are both good news and bad news for the frequentist Barankin approach to global quantum metrology. The good news is that one now has a concrete analytical approach towards symmetric Barankin bounds for multimode Gaussian probes which can be applied for an arbitrary number of test points. The bad news is this paper lays down the admissibility condition as a concrete constraint on locations of test points allowed. Moreover, as all our examples reveal, depending on number and location of test points allowed, the symmetric Barankin bound itself may blow up. As our phase estimation examples showed, this divergence may arise simply due to pathological phase aliasing over parametrization of the test points than any physical reason and removing these pathological test-points immediately furnishes a working Barankin bound. Thus,  an universal symmetric Barankin bound taken as an unrestricted supremum over any number of test points in any location turns out to be way too stringent as a practical approach to global quantum metrology. A noticeable silver lining emerges for the case of a single additional test-point (the so-called Hammersley-Chapman-Robbins limit), where the corresponding symmetric Barankin bound/HCR bound is shown to be finite for all examples within the admissible region. On the formal aspect of quantum Barankin bounds, a significant theoretical development also seems within reach from the form of the main equation in Eq.~\eqref{eq:general_multimode_best_expression} itself. To wit, $[\bm{Q}]_{kl}$ is already a positive semidefinite kernel $\phi(k,l)$, hence by taking the continuuum limit of test-points, we can turn the discrete Barankin optimization problem into an integral operator equation of the Fredholm type and also decompose the kernel via Mercer's theorem to isolate and lift the problematic points (for example, the phase aliasing in single and two-mode phase estimation problems treated here) in a form of spectral regularization. These issues may be treated in more detail in future.  

\paragraph{Acknowledgements} I acknowledge support from National Natural Science Foundation of China for grants
No. 12374482, 1257041746, 12274059, 1251101297 and a talent-introduction scholarship.  

\bibliographystyle{unsrtnat}
\bibliography{barankin_bib}

\begin{thebibliography}{43}
\providecommand{\natexlab}[1]{#1}
\providecommand{\url}[1]{\texttt{#1}}
\expandafter\ifx\csname urlstyle\endcsname\relax
  \providecommand{\doi}[1]{doi: #1}\else
  \providecommand{\doi}{doi: \begingroup \urlstyle{rm}\Url}\fi

\bibitem[Degen et~al.(2017)Degen, Reinhard, and Cappellaro]{degen2017quantum}
Christian~L Degen, Friedemann Reinhard, and Paola Cappellaro.
\newblock {Quantum sensing}.
\newblock \emph{Rev. Mod. Phys.}, 89\penalty0 (3):\penalty0 035002, 2017.
\newblock \doi{https://doi.org/10.1103/RevModPhys.89.035002}.

\bibitem[and Abadie et~al.(2011)and Abadie, Abbott, and Abbott]{2011}
J.~and Abadie, B.~P. Abbott, and R.~et~al Abbott.
\newblock A gravitational wave observatory operating beyond the quantum
  shot-noise limit.
\newblock \emph{Nature Physics}, 7\penalty0 (12):\penalty0 962–965, 2011.
\newblock ISSN 1745-2481.
\newblock \doi{10.1038/nphys2083}.
\newblock URL \url{http://dx.doi.org/10.1038/nphys2083}.

\bibitem[Giovannetti et~al.(2004)Giovannetti, Lloyd, and
  Maccone]{giovannetti2004quantum}
Vittorio Giovannetti, Seth Lloyd, and Lorenzo Maccone.
\newblock {Quantum-enhanced measurements: beating the standard quantum limit}.
\newblock \emph{Science}, 306\penalty0 (5700):\penalty0 1330--1336, 2004.
\newblock URL \url{https://doi.org/10.1126/science.1104149}.

\bibitem[Giovannetti et~al.(2006)Giovannetti, Lloyd, and
  Maccone]{giovannetti2006quantum}
Vittorio Giovannetti, Seth Lloyd, and Lorenzo Maccone.
\newblock {Quantum metrology}.
\newblock \emph{Phys. Rev. Lett.}, 96\penalty0 (1):\penalty0 010401, 2006.
\newblock URL \url{https://doi.org/10.1103/PhysRevLett.96.010401}.

\bibitem[Giovannetti et~al.(2011)Giovannetti, Lloyd, and
  Maccone]{giovannetti2011advances}
Vittorio Giovannetti, Seth Lloyd, and Lorenzo Maccone.
\newblock {Advances in quantum metrology}.
\newblock \emph{Nat. photonics}, 5\penalty0 (4):\penalty0 222--229, 2011.
\newblock URL \url{https://doi.org/10.1038/nphoton.2011.35}.

\bibitem[Montenegro et~al.(2025)Montenegro, Mukhopadhyay, Yousefjani, Sarkar,
  Mishra, Paris, and Bayat]{Montenegro_2025}
Victor Montenegro, Chiranjib Mukhopadhyay, Rozhin Yousefjani, Saubhik Sarkar,
  Utkarsh Mishra, Matteo~G.A. Paris, and Abolfazl Bayat.
\newblock Review: Quantum metrology and sensing with many-body systems.
\newblock \emph{Physics Reports}, 1134:\penalty0 1–62, 2025.
\newblock ISSN 0370-1573.
\newblock \doi{10.1016/j.physrep.2025.05.005}.
\newblock URL \url{http://dx.doi.org/10.1016/j.physrep.2025.05.005}.

\bibitem[Venuti and Zanardi(2007)]{venuti2007quantum}
L.~C. Venuti and P.~Zanardi.
\newblock {Quantum critical scaling of the geometric tensors}.
\newblock \emph{Phys. Rev. Lett.}, 99\penalty0 (9):\penalty0 095701, 2007.
\newblock URL \url{https://doi.org/10.1103/PhysRevLett.99.095701}.

\bibitem[Zanardi et~al.(2008)Zanardi, Paris, and Venuti]{zanardi2008quantum}
Paolo Zanardi, Matteo~GA Paris, and Lorenzo~Campos Venuti.
\newblock {Quantum criticality as a resource for quantum estimation}.
\newblock \emph{Phys. Rev. A}, 78\penalty0 (4):\penalty0 042105, 2008.
\newblock \doi{https://doi.org/10.1103/PhysRevA.78.042105}.

\bibitem[Ilias et~al.(2022)Ilias, Yang, Huelga, and
  Plenio]{ilias2022criticality}
Theodoros Ilias, Dayou Yang, Susana~F Huelga, and Martin~B Plenio.
\newblock {Criticality-Enhanced Quantum Sensing via Continuous Measurement}.
\newblock \emph{PRX Quantum}, 3\penalty0 (1):\penalty0 010354, 2022.
\newblock \doi{https://link.aps.org/doi/10.1103/PRXQuantum.3.010354}.

\bibitem[Rams et~al.(2018)Rams, Sierant, Dutta, Horodecki, and
  Zakrzewski]{rams2018limits}
Marek~M Rams, Piotr Sierant, Omyoti Dutta, Pawe{\l} Horodecki, and Jakub
  Zakrzewski.
\newblock {At the limits of criticality-based quantum metrology: Apparent
  super-Heisenberg scaling revisited}.
\newblock \emph{Phys. Rev. X}, 8\penalty0 (2):\penalty0 021022, 2018.
\newblock \doi{https://doi.org/10.1103/PhysRevX.8.021022}.

\bibitem[Puig et~al.(2025)Puig, Sekatski, Erdman, Abiuso, Calsamiglia, and
  Perarnau-Llobet]{puig2025from}
Ricard Puig, Pavel Sekatski, Paolo~Andrea Erdman, Paolo Abiuso, John
  Calsamiglia, and Mart{\'{\i}} Perarnau-Llobet.
\newblock From dynamical to steady-state many-body metrology: Precision limits
  and their attainability with two-body interactions.
\newblock \emph{PRX Quantum}, 6:\penalty0 030309, Jul 2025.
\newblock \doi{10.1103/PRXQuantum.6.030309}.
\newblock URL \url{https://link.aps.org/doi/10.1103/PRXQuantum.6.030309}.

\bibitem[Zhang et~al.(2024)Zhang, Ma, Liao, Yang, Liu, Ding, Yan, Li, and
  Zhang]{zhang2024rydberg}
Hao Zhang, Yu~Ma, Kaiyu Liao, Wenguang Yang, Zongkai Liu, Dongsheng Ding, Hui
  Yan, Wenhui Li, and Linjie Zhang.
\newblock Rydberg atom electric field sensing for metrology, communication and
  hybrid quantum systems.
\newblock \emph{Science bulletin}, 69\penalty0 (10):\penalty0 1515--1535, 2024.

\bibitem[Mihailescu et~al.(2025)Mihailescu, Campbell, and
  Gietka]{mihailescu2025uncertain}
George Mihailescu, Steve Campbell, and Karol Gietka.
\newblock Uncertain quantum critical metrology: From single- to multiparameter
  sensing.
\newblock \emph{Phys. Rev. A}, 111:\penalty0 052621, May 2025.
\newblock \doi{10.1103/PhysRevA.111.052621}.
\newblock URL \url{https://link.aps.org/doi/10.1103/PhysRevA.111.052621}.

\bibitem[Liu et~al.(2026)Liu, Zuo, Peng, and Xiong]{liu2026cavity}
Zeng-Xing Liu, Xiao-Jie Zuo, Jia-Xin Peng, and Hao Xiong.
\newblock Quantum sensing with cavity optomechanics.
\newblock \emph{Applied Physics Reviews}, 13\penalty0 (1):\penalty0 011307, 01
  2026.
\newblock ISSN 1931-9401.
\newblock \doi{10.1063/5.0237048}.
\newblock URL \url{https://doi.org/10.1063/5.0237048}.

\bibitem[Aspelmeyer et~al.(2014)Aspelmeyer, Kippenberg, and
  Marquardt]{RevModPhys.86.1391}
Markus Aspelmeyer, Tobias~J. Kippenberg, and Florian Marquardt.
\newblock Cavity optomechanics.
\newblock \emph{Rev. Mod. Phys.}, 86:\penalty0 1391--1452, Dec 2014.
\newblock \doi{10.1103/RevModPhys.86.1391}.
\newblock URL \url{https://link.aps.org/doi/10.1103/RevModPhys.86.1391}.

\bibitem[Paris(2009)]{paris2009quantum}
Matteo~GA Paris.
\newblock {Quantum estimation for quantum technology}.
\newblock \emph{Int. J. Quantum Inf.}, 07\penalty0 (supp01):\penalty0 125--137,
  2009.
\newblock \doi{https://doi.org/10.1142/S0219749909004839}.

\bibitem[Hayashi et~al.(2022)Hayashi, Liu, and Yuan]{Hayashi_2022}
Masahito Hayashi, Zi-Wen Liu, and Haidong Yuan.
\newblock Global heisenberg scaling in noisy and practical phase estimation.
\newblock \emph{Quantum Science and Technology}, 7\penalty0 (2):\penalty0
  025030, April 2022.
\newblock ISSN 2058-9565.
\newblock \doi{10.1088/2058-9565/ac5d7e}.
\newblock URL \url{http://dx.doi.org/10.1088/2058-9565/ac5d7e}.

\bibitem[Zhou et~al.(2024)Zhou, Qiu, and Zhang]{zhou2024strict}
Zhao-Yi Zhou, Jing-Tao Qiu, and Da-Jian Zhang.
\newblock Strict hierarchy of optimal strategies for global estimations:
  Linking global estimations with local ones.
\newblock \emph{Phys. Rev. Res.}, 6:\penalty0 L032048, Aug 2024.
\newblock \doi{10.1103/PhysRevResearch.6.L032048}.
\newblock URL \url{https://link.aps.org/doi/10.1103/PhysRevResearch.6.L032048}.

\bibitem[Mukhopadhyay and Bayat(2024)]{mukhopadhyay2024modular}
Chiranjib Mukhopadhyay and Abolfazl Bayat.
\newblock Modular many-body quantum sensors.
\newblock \emph{Phys. Rev. Lett.}, 133:\penalty0 120601, Sep 2024.
\newblock \doi{10.1103/PhysRevLett.133.120601}.
\newblock URL \url{https://link.aps.org/doi/10.1103/PhysRevLett.133.120601}.

\bibitem[Mukhopadhyay et~al.(2025{\natexlab{a}})Mukhopadhyay, Paris, and
  Bayat]{mukhopadhyay2025saturable}
Chiranjib Mukhopadhyay, Matteo~G.A. Paris, and Abolfazl Bayat.
\newblock Saturable global quantum sensing.
\newblock \emph{Phys. Rev. Appl.}, 24:\penalty0 014012, Jul 2025{\natexlab{a}}.
\newblock \doi{10.1103/5wn8-d9ks}.
\newblock URL \url{https://link.aps.org/doi/10.1103/5wn8-d9ks}.

\bibitem[Tsang(2012)]{Tsang_2012}
Mankei Tsang.
\newblock Ziv-zakai error bounds for quantum parameter estimation.
\newblock \emph{Physical Review Letters}, 108\penalty0 (23), 2012.
\newblock ISSN 1079-7114.
\newblock \doi{10.1103/physrevlett.108.230401}.
\newblock URL \url{http://dx.doi.org/10.1103/PhysRevLett.108.230401}.

\bibitem[Lu and Tsang(2016)]{Lu_2016}
Xiao-Ming Lu and Mankei Tsang.
\newblock Quantum weiss-weinstein bounds for quantum metrology.
\newblock \emph{Quantum Science and Technology}, 1\penalty0 (1):\penalty0
  015002, March 2016.
\newblock ISSN 2058-9565.
\newblock \doi{10.1088/2058-9565/1/1/015002}.
\newblock URL \url{http://dx.doi.org/10.1088/2058-9565/1/1/015002}.

\bibitem[Boeyens et~al.(2025)Boeyens, Glatthard, Gandar, Nimmrichter, Correa,
  and Rubio]{Boeyens_2025}
Julia Boeyens, Jonas Glatthard, Edward Gandar, Stefan Nimmrichter, Luis~A
  Correa, and Jesús Rubio.
\newblock On the role of symmetry and geometry in global quantum sensing.
\newblock \emph{Quantum Science and Technology}, 10\penalty0 (4):\penalty0
  045053, October 2025.
\newblock ISSN 2058-9565.
\newblock \doi{10.1088/2058-9565/ae08e1}.
\newblock URL \url{http://dx.doi.org/10.1088/2058-9565/ae08e1}.

\bibitem[Rubio(2022)]{Rubio_2022}
Jesús Rubio.
\newblock Quantum scale estimation.
\newblock \emph{Quantum Science and Technology}, 8\penalty0 (1):\penalty0
  015009, November 2022.
\newblock ISSN 2058-9565.
\newblock \doi{10.1088/2058-9565/aca04b}.
\newblock URL \url{http://dx.doi.org/10.1088/2058-9565/aca04b}.

\bibitem[Rubio et~al.(2021)Rubio, Anders, and Correa]{PhysRevLett.127.190402}
Jes{\'u}s Rubio, Janet Anders, and Luis~A. Correa.
\newblock Global quantum thermometry.
\newblock \emph{Phys. Rev. Lett.}, 127:\penalty0 190402, Nov 2021.
\newblock \doi{10.1103/PhysRevLett.127.190402}.
\newblock URL \url{https://link.aps.org/doi/10.1103/PhysRevLett.127.190402}.

\bibitem[Zeng et~al.(2026)Zeng, Liu, and
  Zhang]{zeng2026globalprecisionlimitscritical}
Neng Zeng, Tao Liu, and Yu-Ran Zhang.
\newblock Global precision limits in critical quantum metrology: From
  cram\'er-rao to ziv-zakai, 2026.
\newblock URL \url{https://arxiv.org/abs/2607.08431}.

\bibitem[Mukhopadhyay et~al.(2025{\natexlab{b}})Mukhopadhyay, Montenegro, and
  Bayat]{Mukhopadhyay_2025}
Chiranjib Mukhopadhyay, Victor Montenegro, and Abolfazl Bayat.
\newblock Current trends in global quantum metrology.
\newblock \emph{Journal of Physics A: Mathematical and Theoretical},
  58\penalty0 (6):\penalty0 063001, February 2025{\natexlab{b}}.
\newblock ISSN 1751-8121.
\newblock \doi{10.1088/1751-8121/adb112}.
\newblock URL \url{http://dx.doi.org/10.1088/1751-8121/adb112}.

\bibitem[Barankin(1949)]{barankin1949locally}
Edward Barankin.
\newblock Locally best unbiased estimates.
\newblock \emph{The Annals of Mathematical Statistics}, 20\penalty0
  (4):\penalty0 477--501, 1949.

\bibitem[Gessner and Smerzi(2023)]{Gessner_2023}
Manuel Gessner and Augusto Smerzi.
\newblock Hierarchies of frequentist bounds for quantum metrology: From
  cramér-rao to barankin.
\newblock \emph{Physical Review Letters}, 130\penalty0 (26), 2023.
\newblock ISSN 1079-7114.
\newblock \doi{10.1103/physrevlett.130.260801}.
\newblock URL \url{http://dx.doi.org/10.1103/PhysRevLett.130.260801}.

\bibitem[Reichert et~al.(2026)Reichert, Navarro, Adesso, Gessner, and
  Sanz]{reichert2026quantumbarankinboundslocal}
Maximilian Reichert, Javier Navarro, Gerardo Adesso, Manuel Gessner, and Mikel
  Sanz.
\newblock Quantum barankin bounds beyond local unbiasedness: Analytic results
  for gaussian states via a right-division framework, 2026.
\newblock URL \url{https://arxiv.org/abs/2609.10157}.

\bibitem[Bhattacharyya(1946)]{bhattacharyya1946some}
A~Bhattacharyya.
\newblock On some analogues of the amount of information and their use in
  statistical estimation.
\newblock \emph{Sankhy{\=a}: The Indian Journal of Statistics (1933-1960)},
  8\penalty0 (1):\penalty0 1--14, 1946.

\bibitem[Hammersley(1950)]{hammersley1950estimating}
John~M Hammersley.
\newblock On estimating restricted parameters.
\newblock \emph{Journal of the Royal Statistical Society. Series B
  (Methodological)}, 12\penalty0 (2):\penalty0 192--240, 1950.

\bibitem[Chapman and Robbins(1951)]{chapman1951minimum}
Douglas~G Chapman and Herbert Robbins.
\newblock Minimum variance estimation without regularity assumptions.
\newblock \emph{The Annals of Mathematical Statistics}, pages 581--586, 1951.

\bibitem[Bargmann(1961)]{bargmann1961hilbert}
Valentine Bargmann.
\newblock On a hilbert space of analytic functions and an associated integral
  transform part i.
\newblock \emph{Communications on pure and applied mathematics}, 14\penalty0
  (3):\penalty0 187--214, 1961.

\bibitem[Bargmann(1967)]{bargmann1967hilbert}
Valentine Bargmann.
\newblock On a hilbert space of analytie functions and an associated integral
  transform. part ii. a family of related function spaces application to
  distribution theory.
\newblock \emph{Communications on pure and applied mathematics}, 20\penalty0
  (1):\penalty0 1--101, 1967.

\bibitem[Dodonov and Man'ko(2003)]{dodonov2003theory}
Victor~V Dodonov and Vladimir~Ivanovich Man'ko.
\newblock \emph{Theory of nonclassical states of light}.
\newblock CRC Press, 2003.

\bibitem[Dodonov et~al.(1994)Dodonov, Man'ko, and Man'ko]{PhysRevA.50.813}
V.~V. Dodonov, O.~V. Man'ko, and V.~I. Man'ko.
\newblock Multidimensional hermite polynomials and photon distribution for
  polymode mixed light.
\newblock \emph{Phys. Rev. A}, 50:\penalty0 813--817, Jul 1994.
\newblock \doi{10.1103/PhysRevA.50.813}.
\newblock URL \url{https://link.aps.org/doi/10.1103/PhysRevA.50.813}.

\bibitem[Mehler(1868)]{mehler1868ueber}
Ferdinand~Gustav Mehler.
\newblock Ueber die vertheilung der statischen elektricit{\"a}t in einem von
  zwei kugelkalotten begrenzten k{\"o}rper.
\newblock 1868.

\bibitem[Kibble(1945)]{kibble1945extension}
Walter~Frederick Kibble.
\newblock An extension of a theorem of mehler's on hermite polynomials.
\newblock In \emph{Mathematical Proceedings of the Cambridge Philosophical
  Society}, volume~41, pages 12--15. Cambridge University Press, 1945.

\bibitem[Slepian(1972)]{slepian1972symmetrized}
David Slepian.
\newblock On the symmetrized kronecker power of a matrix and extensions of
  mehler’s formula for hermite polynomials.
\newblock \emph{SIAM Journal on Mathematical Analysis}, 3\penalty0
  (4):\penalty0 606--616, 1972.

\bibitem[Cenni et~al.(2022)Cenni, Lami, Acín, and Mehboudi]{Cenni_2022}
Marina~F.B. Cenni, Ludovico Lami, Antonio Acín, and Mohammad Mehboudi.
\newblock \emph{Quantum}, 6:\penalty0 743, 2022.
\newblock ISSN 2521-327X.
\newblock \doi{10.22331/q-2022-06-23-743}.
\newblock URL \url{http://dx.doi.org/10.22331/q-2022-06-23-743}.

\bibitem[Gradshteyn and Ryzhik(2014)]{gradshteyn2014table}
Izrail~Solomonovich Gradshteyn and Iosif~Moiseevich Ryzhik.
\newblock \emph{Table of integrals, series, and products}.
\newblock Academic press, 2014.

\bibitem[Woodbury(1950)]{woodbury1950inverting}
Max~A Woodbury.
\newblock \emph{Inverting modified matrices}.
\newblock Department of Statistics, Princeton University, 1950.

\end{thebibliography}

\appendix

\section{Admissibility Criterion}

From the main text, we have 
\begin{equation}
    [\bm{Q}]_{kl} {=} 2\sum_{\textbf{m},\textbf{n}} \frac{(\sigma_k)_{\textbf{mn}} (\sigma_l)_{\textbf{nm}}}{\lambda_{\textbf{m}}+\lambda_{\textbf{n}}}
\end{equation}

\noindent thus for diagonal elements, 
\begin{align}
    [\bm{Q}]_{kk} &= 2\sum_{\textbf{m},\textbf{n}} \frac{(\sigma_k)_{\textbf{mn}} (\sigma_k)^*_{\textbf{mn}}}{\lambda_{\textbf{m}}+\lambda_{\textbf{n}}} \\
    & \leq \sum_{\textbf{m},\textbf{n}} \frac{|(\sigma_k)_{\textbf{mn}}|^2} {\sqrt{\lambda_{\textbf{m}}\lambda_{\textbf{n}}}} = \frac{1}{\mathcal{Z}}\sum_{\textbf{m},\textbf{n}} |(\sigma_k)_{\textbf{mn}}|^2\prod_{j=1}^N q_j^{-(m_j + n_j)/2} \\
    &= \textrm{Tr}[\tau^{-1/2}\sigma_k\tau^{-1/2}\sigma_k] = \textrm{Tr}[(\tau^{-1/4}\sigma_k\tau^{-1/4})^2]
\end{align}

 \noindent In other words, $[\bm{Q}]_{kk}$ is guaranteed to be finite whenever $\Upsilon{=}\tau^{-1/4}\sigma_k\tau^{-1/4}$ is Hilbert-Schmidt, or its Wigner function is square-integrable. Since $\Upsilon$ is a Gaussian operator, therefore this condition is equivalent to proving covariance matrix of $\Upsilon$ is strictly positive-definite, i.e., $V_{\Upsilon} > 0$. \\

\noindent We will now use the following well-known identity on covariance matrix of product of two Gaussian operators $A$ and $B$ 

\begin{equation}
    V_{AB} = V_A - (V_A-i\Omega)(V_A+V_B)^{-1}(V_A + i\Omega)
\end{equation}

\noindent Physically, this simply means the product of Gaussian operators in Hilbert space is a convolution in phase space and the Schur complement structure on the right hand side is the artifact of integrating out the second subsystem in phase space. Using this identity twice yields the formula we really need.

\begin{align}
    V_{ABA} &= V_{AB}-(V_{AB}-i\Omega)(V_{AB}+V_A)^{-1} (V_{AB}+i\Omega) \\
    &=  V_A + [(V_A + V_B)^{-1}-2V_A (V_A^2 -1)^{-1}]^{-1} 
\end{align}

 \noindent where the last line follows from the Woodbury matrix identity \cite{woodbury1950inverting}. Now, we apply this formula to $\Upsilon {=} \tau^{-1/4}\sigma_k\tau^{-1/4}$ with $V_A{=} - \mathcal{V}_1 {=} -\bigoplus_{j} \coth\left(\dfrac{1} {8T_j}\right)\mathbb{I}_2$ which is the covariance matrix of $\tau^{-1/4}$ and $V_B{=}V_k$ to get 

 \begin{align}
     V_{\Upsilon} &=  -\mathcal{V}_1 + [(-\mathcal{V}_1 + V_k)^{-1}+2\mathcal{V}_1 (\mathcal{V}_1^2 -1)^{-1}]^{-1}  \\
     &= -\mathcal{V}_1 + [(-\mathcal{V}_1 + V_k)^{-1}+\mathcal{V}_2]^{-1}
 \end{align}

\noindent where $\mathcal{V}_2 = 2 \mathcal{V}_1 (\mathcal{V}_1^2-1)^{-1} = \bigoplus_{j} \sinh\left(\dfrac{1} {4T_j}\right)\mathbb{I}_2$. Now, we denote $\mathcal{V}_3{=}\bigoplus_{j} \coth\left(\dfrac{1} {4T_j}\right)\mathbb{I}_2$ and intend to prove that $V_k < \mathcal{V}_3 $ implies $V_\Upsilon > 0 $. That is, we have to prove 

\begin{equation}
    \left(\mathcal{V}_2 - (\mathcal{V}_1 - V_k)^{-1}\right)^{-1} > \mathcal{V}_1 \iff  0 < \mathcal{V}_2 - (\mathcal{V}_1 - V_k)^{-1} < \mathcal{V}_1^{-1}
\end{equation}\\

\noindent We note now two identities that will become useful and can be proved readily - (i)  $\mathcal{V}_1 \mathcal{V}_2 {=} \mathbb{I}{+} \mathcal{V}_2 \mathcal{V}_3$ i.e., $\mathcal{V}_1 - \mathcal{V}_3 = \mathcal{V}_2^{-1}$, (ii) $(\mathcal{V}_2 - \mathcal{V}_1^{-1})^{-1} = \mathcal{V}_1 - \mathcal{V}_3^{-1}.$ Let us now prove the left requisite inequality

\begin{align}
     & \mathcal{V}_1 - V_k  = \mathcal{V}_1 - \mathcal{V}_3 + \mathcal{V}_3 - V_k = \mathcal{V}_2^{-1} + \mathcal{V}_3 - V_k > \mathcal{V}_2^{-1} \\
     \implies & (\mathcal{V}_1-V_k)^{-1} < \mathcal{V}_2  \implies 0 < \mathcal{V}_2 - (\mathcal{V}_1 - V_k)^{-1}
\label{eq:appendix_upsilon_1}
 \end{align}

\noindent Let us now prove the right inequality. From the uncertainty relation, $V_k + i\Omega \geq 0 \implies  V_k \geq \Omega^TV_k^{-1}\Omega \implies \Omega^T\mathcal{V}_3^{-1}\Omega=\mathcal{V}_3^{-1}$. Therefore, $\mathcal{V}_1 - V_k < \mathcal{V}_1 - \mathcal{V}_3^{-1}=  (\mathcal{V}_2 - \mathcal{V}_1^{-1})^{-1}$. Thus, $(\mathcal{V}_1 - V_k)^{-1} > \mathcal{V}_2 - \mathcal{V}_1^{-1} \implies \mathcal{V}_2 - (\mathcal{V}_1 - V_k)^{-1} < \mathcal{V}_1^{-1} $. This completes the sufficiency claim of of the admissibility condition of the main text.

\subsection{Proof of necessity for phase estimation}

We shall now present the proof of the admissibility condition being necessary for the single and two-mode phase estimation problems. The single-mode case is worked out in full and the two-mode case is sketched. 

\paragraph{Single-mode phase estimation:} We remember the elliptic-integral formula quoted in the main-text in Eq.~\eqref{eq:ellipticintegral} for single-mode phase estimation and also remember that the elliptic integral $K(\bullet)$ of the first kind blows up $\xi_{kl} \to 1$. From Cauchy-Schwarz it suffices to check the divergence behaviour of diagonals $\xi_{kk}$, i.e., the limit $\xi_{kk}\to1$. \\

\noindent Solving the equation $\xi_{kk}=1$ explicitly yields

\begin{align}
&\frac{\frac14\textrm{sech}^2\left(\frac1{2T}\right)
+2\cosh\left(\frac1T\right)
\sinh^4(2r)\sin^4\Delta_k}{ 2\sinh^2(2r)\sin^2\Delta_k 
[1{+}\sinh^2(2r)\sin^2\Delta_k]
} = 1  \\
\implies & \frac14\textrm{sech}^2\left(\frac1{2T}\right)
+2\cosh\left(\frac1T\right)
\sinh^4(2r)\sin^4\Delta_k  =2\sinh^2(2r)\sin^2\Delta_k 
[1{+}\sinh^2(2r)\sin^2\Delta_k] \\
\implies & \frac14\textrm{sech}^2\left(\frac1{2T}\right) - 2\sinh^2(2r)\sin^2\Delta_k = (2-2 \cosh(1/T)) \sinh^4(2r)\sin^4\Delta_k \\
\implies & 4 \sinh^4 (2r) \sin^4 \Delta_k  \sinh^2 (1/2T) - 2 \sinh^2 (2r) \sin^2 \Delta_k + \frac14\textrm{sech}^2\left(\frac1{2T}\right) = 0 
\end{align}

\noindent The above is a quadratic equation in $\sinh^2(2r) \sin^2 \Delta_k$ with the solutions 

\begin{align}
   \sin^2 \Delta_k &= \dfrac{-2 \pm \sqrt{4-4\textrm{sech}^2(1/2T) \sinh^2(1/2T)}}{8 \sinh^2(2r) }  \\
    &=  \dfrac{1\pm \textrm{sech}(1/2T)}{4 \sinh^2(2r)} = \dfrac{1}{8 \sinh^2(2r) \cosh^2(1/4T) \cosh (1/2T)}
\end{align}

That is, $|\sin \Delta_k| = \dfrac{1}{\sqrt{8 \sinh^2(2r) \cosh^2(1/4T) \cosh (1/2T)}} $ which is precisely the admissibility condition quoted in the text, but notice it is necessary here since $|\sin \Delta_k| > \dfrac{1}{\sqrt{8 \sinh^2(2r) \cosh^2(1/4T) \cosh (1/2T)}}$ would lead us to the diverging elliptic integral. This completes the proof.

 \paragraph{Two-mode phase estimation:} We follow the same line of argument as single-mode estimation, as we note that the Barankin elements remain finite iff $\mathscr{A}_{kk} > 2 |\mathscr{B}_{kk}|$. We do not fully work out the algebra here, but the interested reader may verify the resulting quadratic equation yields exactly the admissibility condition quoted in the main text as the necessary condition. 
\section{Proof of \eqref{eq:ellipticintegral}}

Applying Eq.~\eqref{eq:general_multimode_best_expression} for our problem, we get
\begin{equation}
    \displaystyle{[\bm{Q}]_{kl} = \frac{TC_k C_l}{1-q} \int_{-\infty}^{\infty} \frac{dt}{\cosh(\pi Tt) \sqrt{d_{kl}-2p_{kl} \cos(2t+\delta_{kl}) } }}
\end{equation}
\noindent where $p_{kl}{=}\frac{|A_kA_l|}{q}, \delta_{kl}= \arg A_l {-} \arg A_k$ and 
$d_{kl}{=}1-\frac{2B_kB_l}{q}{+} \frac{\left(|A_k|^2{-}B_k^2\right)\left(|A_l|^2{-}B_l^2 \right)}{q^2}$. Now we introduce $P_{kl}{=}\frac{C_kC_l}{\pi(1-q)\sqrt{p_{kl}}}$ and $\xi_{kl}{=}d_{kl}/2p_{kl}$. It can be checked that these quantities simplify to their quoted values in the main text. In terms of these quantities, we now rewrite the Barankin matrix elements as 

\begin{equation}
    \displaystyle{[\bm{Q}]_{kl} = \pi T P_{kl} \sqrt{a_{kl}} \int_{-\infty}^{\infty} \frac{dt}{\cosh(\pi Tt) \sqrt{1-2a_{kl} \cos(2t+\delta_{kl}) + a_{kl}^2 } }}
\end{equation}

\noindent Now, we recall the following identity for elliptic integrals of first kind $K(\bullet)$ and third kind $\Pi(\bullet,\bullet)$ 

\begin{equation}
    \frac{\pi}{2\sqrt{1-2a_{kl}\cos(2t+\delta_{kl})+a_{kl}^2}}= \Pi(a_{kl}e^{i(2t+\delta_{kl})},a_{kl}^2) + \Pi(a_{kl}e^{-i(2t+\delta_{kl})},a_{kl}^2) - K(a_{kl}^2)
\end{equation}
 \noindent and denote $\Pi(a_{kl}e^{i(2t+\delta_{kl})},a_{kl}^2){=}g^{(+)}_{kl}(t)$ and $\Pi(a_{kl}e^{-i(2t+\delta_{kl})},a_{kl}^2){=}g^{(-)}_{kl}(t){=}{g^{(+)}_{kl}}^*(t)$ to write the Barankin matrix elements as 

 \begin{align}
    \displaystyle{[\bm{Q}]_{kl} = 2TP_{kl}\sqrt{a_{kl}}\int_{-\infty}^{\infty}\frac{-K(a_{kl}^2)+ g^{(+)}_{kl}(t)+ g^{(-)}_{kl}(t)}{\cosh(\pi Tt )}} dt \\ = 2P_{kl}\sqrt{a_{kl}}\left[-K(a_{kl}^2) + 2T~\textrm{Re} \int_{-\infty}^{\infty} \frac{dtg^{(+)}_{kl}(t) }{\cosh(\pi T t)}\right]
\end{align}

\noindent The integral above is familiar from condensed matter physics with poles at Matsubara frequencies $t_\mu{=}\frac{i(2\mu+1)}{2T}$ for $\mu\in\mathbb{Z}$. By choosing the contour as the upper half-plane and applying the residue theorem, we obtain the Matsubara summation formula 

\begin{equation}
     \int_{-\infty}^{\infty} \frac{dtg^{(+)}_{kl}(t) }{\cosh(\pi T t)} = \frac{2}{T} \sum_{\mu=0}^{\infty} (-1)^{\mu} g_{kl}^{(+)} \left(\frac{i(2\mu + 1)}{2T}\right)
\end{equation}

\noindent Finally, putting everything together, the Barankin matrix elements are written as 

\begin{align}
       \displaystyle{[\bm{Q}]_{kl} = 2P_{kl}\sqrt{a_{kl}}\left[-K(a_{kl}^2) + 4~\textrm{Re} \sum_{\mu=0}^{\infty} (-1)^{\mu} g_{kl}^{(+)} \left(\frac{i(2\mu + 1)}{2T}\right)\right]} \\
        \displaystyle{={}2P_{kl}\sqrt{a_{kl}}
\Bigg[
K(a_{kl}^2) +4\sum_{\mu=0}^{\infty}(-1)^\mu
\operatorname{Re}\Big[
\Pi\left(
a_{kl}e^{-\frac{2\mu+1}{T} + i\delta_{kl}}
,  a_{kl}^2
\right)
-K(a_{kl}^2)
\Big]
\Bigg]}
\end{align}

\noindent This is Eq.~\eqref{eq:ellipticintegral} quoted in the main text.

\end{document}